\documentclass[conference,compsoc]{IEEEtran}

\ifCLASSOPTIONcompsoc
  \usepackage[nocompress]{cite}
\else
  \usepackage{cite}
\fi

\usepackage{graphicx}
\usepackage{tikz}
\usetikzlibrary{arrows.meta,backgrounds,positioning,fit,decorations.pathreplacing,shapes.geometric,patterns}
\usepackage{amsmath,amssymb}
\usepackage{booktabs,tabularx}
\usepackage{xcolor}
\usepackage{listings}
\usepackage{algorithm}
\usepackage{algpseudocode}
\definecolor{leanKeyword}{HTML}{245A91}
\definecolor{leanName}{HTML}{784B91}
\definecolor{leanComment}{HTML}{34756F}
\lstdefinelanguage{QuietusLean}{
  morekeywords={def,theorem,inductive,structure,where,by,match,with,let,in,if,then,else},
  sensitive=true,
  morecomment=[l]{--}
}
\lstdefinestyle{quietuslean}{
  language=QuietusLean,
  basicstyle=\ttfamily\footnotesize,
  keywordstyle=\color{leanKeyword}\bfseries,
  commentstyle=\color{leanComment}\itshape,
  emph={UnsafeAt,established_sound,Model,State,SiteKind,Prop,TraceSafe},
  emphstyle=\color{leanName},
  columns=fullflexible,breaklines=true,breakatwhitespace=true,
  frame=none,aboveskip=4pt,belowskip=4pt,
  xleftmargin=7pt,xrightmargin=0pt,showstringspaces=false,
  extendedchars=true,
  literate={∀}{{$\forall$}}1 {→}{{$\to$}}1 {≠}{{$\neq$}}1 {∈}{{$\in$}}1
}
\usepackage{url}
\usepackage[hidelinks]{hyperref}

\title{Quietus: Detecting False Finality in DMA Buffer Reclamation}

\author{\IEEEauthorblockN{Samarth Narang and Brandon Reagen}
\IEEEauthorblockA{New York University\\
\{sn2910, bjr5\}@nyu.edu}}

\begin{document}
\maketitle

\begin{abstract}
Direct memory access (DMA) lets devices read and write memory
independently of the CPU, so a driver can safely hand a buffer to a new
owner only after every operation that can access that memory has
finished. In practice, however, drivers often release or reuse buffers
right after requesting a stop or observing a single completion event,
which lets queued descriptors, asynchronous completion callbacks, or
deferred bounce-buffer copybacks outlive that handoff and overwrite
memory that now belongs to the new owner. We call this failure
\emph{false finality}, and catching it requires tracking operations
across execution contexts while accounting for the actual retirement
guarantees of the underlying DMA provider.

We present \textbf{QUIETUS}, a framework that
detects unsafe DMA buffer reclamation by checking \emph{authority-set
finality}, the requirement that no hardware or software operation from
a buffer's previous use can still access it once a new owner takes
over. We formalize this property in Lean and build a verified checker
that analyzes reconstructed driver lifecycles using each DMA provider's
retirement guarantees. The checker shows how each reported violation
occurs within the model and establishes safe retirement only when every
modeled path is safe. We applied QUIETUS to Linux and Zephyr and
uncovered 32 machine-checked DMA lifecycle violations across 29
drivers, and reproduced representative violations on physical hardware
and in kernel emulation, demonstrating writes into a new owner's memory
on embedded hardware and use-after-free writes in Linux.

\end{abstract}

\section{Introduction}
\label{sec:introduction}

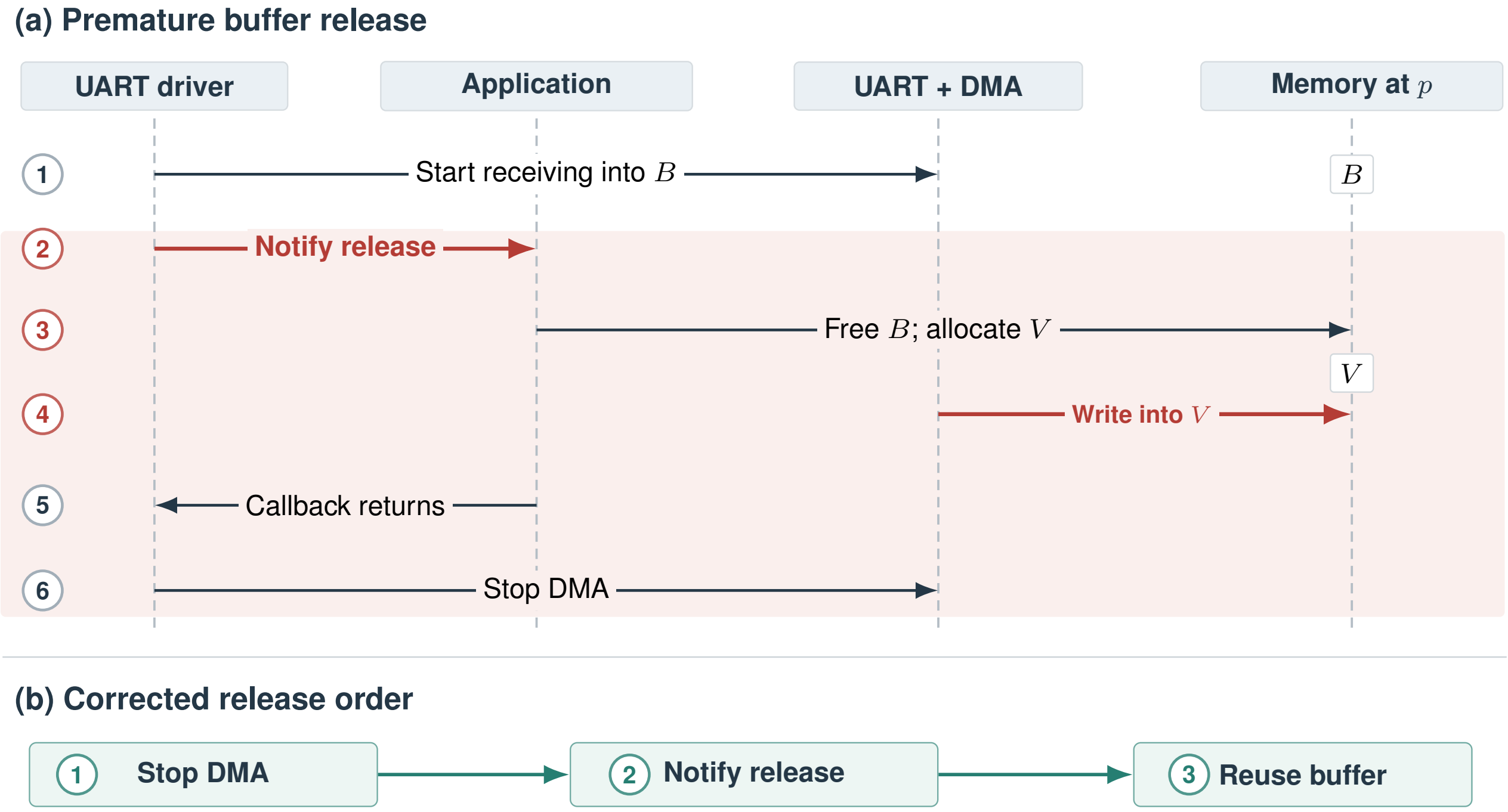
\begin{figure*}[t]
  \centering
  \resizebox{\textwidth}{!}{
\definecolor{qink}{HTML}{243746}
\definecolor{qmuted}{HTML}{8B9AA6}
\definecolor{qlight}{HTML}{EAF0F4}
\definecolor{qbad}{HTML}{B43C35}
\definecolor{qbadbg}{HTML}{FAEFED}
\definecolor{qgood}{HTML}{267E72}
\definecolor{qgoodbg}{HTML}{EDF6F3}
\begin{tikzpicture}[x=1cm,y=1cm,>=Latex,font=\sffamily\footnotesize,
  event/.style={-Latex,thick,draw=qink},
  bad/.style={-Latex,line width=1.15pt,draw=qbad},
  lane/.style={densely dashed,draw=qmuted!65,line width=.65pt},
  header/.style={draw=qmuted!35,fill=qlight,rounded corners=1.5pt,
    minimum height=.49cm,align=center,font=\sffamily\footnotesize\bfseries,
    text=qink},
  goodbox/.style={draw=qgood!65,fill=qgoodbg,rounded corners=2pt,
    minimum height=.65cm,align=center,font=\sffamily\footnotesize\bfseries,
    text=qink},
  numlabel/.style={circle,draw=qmuted!80,fill=white,text=qink,
    minimum size=.40cm,inner sep=0pt,font=\sffamily\scriptsize\bfseries,
    line width=.8pt},
  badnum/.style={numlabel,draw=qbad!80,text=qbad},
  goodnum/.style={numlabel,draw=qgood!80,text=qgood}]

\node[anchor=west,font=\sffamily\small\bfseries,text=qink] at (.15,7.48)
  {(a) Premature buffer release};
\node[header,minimum width=2.72cm] at (1.70,6.83) {UART driver};
\node[header,minimum width=3.18cm] at (5.60,6.83) {Application};
\node[header,minimum width=2.94cm] at (9.70,6.83) {UART + DMA};
\node[header,minimum width=3.08cm] at (13.92,6.83) {Memory at $p$};

\foreach \x in {1.70,5.60,9.70,13.92} {
  \draw[lane] (\x,6.50) -- (\x,1.30);
}

\begin{scope}[on background layer]
  \fill[qbadbg,rounded corners=1.5pt] (.13,1.41) rectangle (15.48,5.35);
\end{scope}

\draw[event] (1.70,5.93) -- (9.70,5.93);
\node[fill=white,inner sep=2pt] at (5.70,5.93) {Start receiving into $B$};
\node[draw=qmuted!40,fill=white,rounded corners=1pt,inner sep=2.8pt]
  at (13.92,5.93) {$B$};
\node[numlabel] at (.56,5.93) {1};

\draw[bad] (1.70,5.17) -- (5.60,5.17);
\node[fill=qbadbg,inner sep=2pt,text=qbad,font=\sffamily\footnotesize\bfseries]
  at (3.65,5.17) {Notify release};
\node[badnum] at (.56,5.17) {2};

\draw[event] (5.60,4.34) -- (13.92,4.34);
\node[fill=qbadbg,inner sep=2pt] at (9.70,4.34) {Free $B$; allocate $V$};
\node[draw=qmuted!40,fill=white,rounded corners=1pt,inner sep=2.8pt]
  at (13.92,3.90) {$V$};
\node[badnum] at (.56,4.34) {3};

\draw[bad] (9.70,3.48) -- (13.92,3.48);
\node[fill=qbadbg,inner sep=2pt,text=qbad,font=\sffamily\scriptsize\bfseries]
  at (11.78,3.48) {Write into $V$};
\node[badnum] at (.56,3.48) {4};

\draw[event] (5.60,2.55) -- (1.70,2.55);
\node[fill=qbadbg,inner sep=2pt] at (3.65,2.55) {Callback returns};
\node[numlabel] at (.56,2.55) {5};

\draw[event] (1.70,1.68) -- (9.70,1.68);
\node[fill=qbadbg,inner sep=2pt] at (5.70,1.68) {Stop DMA};
\node[numlabel] at (.56,1.68) {6};

\draw[draw=qmuted!45] (.15,1.00) -- (15.50,1.00);
\node[anchor=west,font=\sffamily\small\bfseries,text=qink] at (.15,.55)
  {(b) Corrected release order};
\node[goodbox,minimum width=3.55cm] (s1) at (2.20,-.20) {Stop DMA};
\node[goodbox,minimum width=3.75cm] (s2) at (7.82,-.20) {Notify release};
\node[goodbox,minimum width=3.45cm] (s3) at (13.42,-.20) {Reuse buffer};
\node[goodnum] at (.91,-.20) {1};
\node[goodnum] at (6.55,-.20) {2};
\node[goodnum] at (12.26,-.20) {3};
\draw[-Latex,line width=1.0pt,draw=qgood] (s1.east) -- (s2.west);
\draw[-Latex,line width=1.0pt,draw=qgood] (s2.east) -- (s3.west);
\end{tikzpicture}}
  \caption{Premature DMA buffer reclamation in Zephyr's STM32 UART driver (a) versus our corrected release order (b).}
  \label{fig:stm32_false_finality}
\end{figure*}

Direct memory access (DMA) allows hardware peripherals to read and write
system memory independently of the CPU, which makes strict buffer ownership
vital inside device drivers. Before we free a DMA buffer or hand it over to
another software component, we must ensure that every operation from its
previous use has lost the ability to perform a conflicting access on that
memory. Waiting for a single transfer event to complete or simply issuing a
stop request to a controller cannot establish this guarantee on its own,
because previously queued descriptors may still execute on the channel,
asynchronous completion callbacks may still modify shared driver state, and
the kernel's DMA unmapping path may copy data from a temporary bounce buffer
back into the original allocation long after the hardware itself has stopped~\cite{linuxDmaEngine,linux_swiotlb}.

Reasoning about these buffer lifetimes across real driver source code is
difficult because a single transfer spans several asynchronous execution
contexts. A driver typically prepares and submits a DMA transfer in one
routine, processes completion events inside an interrupt or tasklet callback,
and reclaims the underlying memory along a separate timeout, flush, or
teardown path. Determining whether reclamation is safe requires us to trace
how the driver orders these steps across every path while accounting for the
exact guarantees of the underlying DMA controller and kernel interfaces,
since termination calls frequently return while hardware work remains in
flight and a single completion event may cover only one stage of a transfer.

We observed the consequences of premature buffer reclamation across three
production drivers. In Zephyr's STM32 UART driver, the disable path returned
a receive buffer to the application while the DMA stream could still write
incoming serial bytes into it, allowing an external UART peer on our board
to corrupt a newly allocated object at that address until our patch stopped
DMA before delivering the release notification. In Linux's SH~Mobile
I\textsuperscript{2}C driver, a receive timeout path freed its DMA buffer
before unmapping it, allowing a deferred bounce-buffer copyback to write
received bytes directly into freed kernel memory even after the hardware
channel had stopped. In Linux's Samsung UART driver, a completion callback
that survived a transmit buffer flush subtracted already discarded bytes
from the freshly zeroed FIFO counter, wrapping the counter and leaving the
driver waiting forever for output that no longer existed.

We present \textbf{QUIETUS}\footnote{From \emph{Hamlet} (III.i),
referring to the final settlement of an account.}, a verification framework
that checks DMA buffer reclamation against a property we call
\emph{authority-set finality}, which requires that whenever a buffer is
published to a new owner, every \emph{authority} from its previous use that
can make a conflicting access has already retired. Our
semantics represents device transfers, queued descriptors, callbacks, and
deferred copybacks as distinct authorities while preserving the events and
provider guarantees needed to retire each, letting one checker explain why
hardware completion can leave a callback outstanding, why a stop request can
leave a transfer active, and why unmapping can still write memory after both
finish. We formalize this semantics in Lean~\cite{demoura2021lean4}, prove that finality at every
handoff prevents stale accesses, and verify an executable checker that
produces violation witnesses and establishes finality under explicit
completeness premises. These guarantees apply to our reconstructed models,
while source review establishes their correspondence to driver code and
validates provider contracts. When a driver instead suppresses an access
through a state guard, safety additionally requires a driver invariant, as
our Samsung UART analysis shows (Sections~\ref{sec:formalization}
and~\ref{sec:samsung-case}).

To analyze existing C drivers without modifying them, we reconstruct
lifecycle models around candidate release sites by following function calls,
conditional branches, and registered callbacks across the driver
(Section~\ref{sec:quietus-design}). Among the closest prior work, kernel
documentation states informal synchronization rules~\cite{linuxDmaEngine},
RVM avoids reclaiming DMA buffers until a driver exits~\cite{williams2008rvm},
and a formal model of I/O separation assumes that deactivating a device
immediately halts all of its transfers~\cite{yu2021ioseparation}. By contrast, we check whether
each individual hardware transfer, callback, and copyback has retired at the
exact moment a running driver hands off a buffer
(Section~\ref{sec:related-work}).

Across Linux and Zephyr, we uncovered 32 DMA lifecycle violations in 29
drivers and conducted a separate census of bounce-buffer unmap paths that
uncovered additional release-before-copyback defects, including a
reproducible use-after-free bug during receive ring teardown in an Ethernet
driver (Sections~\ref{sec:evaluation} and~\ref{sec:case-studies}).

This paper makes three main contributions.
\begin{itemize}
  \item \textbf{A unified semantics of DMA retirement.} We formalize hardware
  transfers, completion callbacks, and deferred copybacks in Lean and prove
  that \emph{authority-set finality} characterizes the buffer handoffs that
  prevent stale accesses.

  \item \textbf{A verified lifecycle checker.} We build an executable checker
  proved sound against our semantics to evaluate reconstructed driver
  lifecycles under provider retirement contracts, producing concrete witness
  traces for violations and establishing safe retirement under explicit
  completeness flags.

  \item \textbf{Production findings and experimental validation.} We identify
  32 lifecycle violations across 29 Linux and Zephyr drivers, reproduce
  representative corruption and availability bugs on hardware and in
  emulation, and show through ablations that dropping queued work,
  request-only stops, or software authorities misses unsafe handoffs.
\end{itemize}
We make an anonymized artifact available at
\url{https://anonymous.4open.science/r/quietus-artifact-4F4C/}.

\section{Motivation and Problem Definition}
\label{sec:motivating-example}

\subsection{Motivating Example}

An STM32 application running Zephyr passes a receive buffer to the UART
driver, which configures DMA to write incoming bytes directly into memory.
Although the application owns the storage, it cannot safely reclaim it
until the transfer loses access. When the application disables reception,
the driver invokes a release callback to signal that the buffer is free to
use again. Because the API permits immediate freeing or reuse inside that
callback~\cite{zephyr_uart_async}, the driver must retire all DMA writes before invoking it.

Zephyr's STM32 UART driver violates this requirement when stopping
reception, as shown in Figure~\ref{fig:stm32_false_finality}(a). After the
driver configures DMA to receive into buffer $B$ at address $p$ (step~1),
disabling reception flushes received data and fires the release callback
(step~2) before disabling peripheral DMA requests or stopping the channel.
Because the callback runs synchronously on the calling thread, the
application can free $B$ and allocate a new object $V$ at the same address
$p$ (step~3), allowing incoming UART bytes to write directly into $V$
(step~4) before the callback returns (step~5) and the driver finally stops
DMA (step~6).

Preventing this corruption requires reversing the order of buffer release
and DMA termination, as shown in Figure~\ref{fig:stm32_false_finality}(b).
Our patched driver first disables peripheral DMA requests and stops the DMA
channel (step~1), and only then invokes the release callback (step~2) so the
application can safely reuse the buffer (step~3), provided that the
controller's stop operation waits for outstanding writes to finish.

\subsection{DMA Lifecycle Failure Mechanisms}
\label{sec:failure-mechanisms}

\begin{figure}[!b]
  \centering
\providecolor{qEdge}{HTML}{333333}%
\providecolor{qBorder}{HTML}{666666}%
\providecolor{qLiveFill}{HTML}{FBEBCF}%
\providecolor{qLiveBorder}{HTML}{B77A0C}%
\providecolor{qRetiredFill}{HTML}{D8EFEA}%
\providecolor{qRetiredBorder}{HTML}{12715F}%
\providecolor{qDevFill}{HTML}{DCE3EA}%
\providecolor{qDevBorder}{HTML}{5B6B7B}%
\providecolor{qMuted}{HTML}{6B6B6B}%
\providecolor{qLabel}{HTML}{222222}%
\providecolor{qGuide}{HTML}{D4D4D4}%
\begin{tikzpicture}[
    x=1mm, y=1mm,
    font=\scriptsize,
    >={Stealth[length=4pt,width=3.2pt]},
    lane/.style={font=\scriptsize\bfseries, text=qLabel, anchor=east,
                 inner sep=0pt},
    guide/.style={draw=qGuide, line width=0.4pt},
    dev/.style={draw=qDevBorder, fill=qDevFill, line width=0.45pt},
    auth/.style={draw=qLiveBorder, fill=qLiveFill, line width=0.45pt},
    live/.style={draw=qRetiredBorder, fill=qRetiredFill, line width=0.45pt},
    reused/.style={draw=qBorder, fill=white, line width=0.45pt},
    freed/.style={draw=qBorder, line width=0.45pt, fill=white,
                  postaction={pattern=north east lines, pattern color=qBorder}},
    inbar/.style={text=qLabel, inner sep=0pt},
    inauth/.style={inbar, fill=qLiveFill, inner sep=0.6pt},
    inwhite/.style={inbar, fill=white, inner sep=0.6pt},
    hit/.style={->, line width=1pt, draw=qLiveBorder},
    hitlbl/.style={text=qLiveBorder, anchor=west, inner sep=0pt,
                   font=\scriptsize\bfseries},
    ev/.style={circle, draw=qEdge, fill=white, line width=0.45pt,
               inner sep=0pt, minimum size=2.2mm},
    title/.style={font=\footnotesize\bfseries, text=qLabel, anchor=base west,
                  inner sep=0pt},
    take/.style={font=\scriptsize\itshape, text=qMuted, anchor=base east,
                 inner sep=0pt},
    reclaim/.style={draw=qEdge, dashed, line width=0.75pt},
  ]
  \def\yD{0}\def\yS{-6}\def\yM{-12}\def\W{70}\def\X{30}
  \newcommand{\qband}[4]{\draw[#4] (#1,#3+2.1) rectangle (#2,#3-2.1);}
  \newcommand{\qpanel}[3]{%
    \node[title] at (-15,5.2) {#1};
    \node[take] at (\W,5.2) {#2};
    \node[lane] at (-1.5,\yD) {Device};
    \node[lane] at (-1.5,\yS) {Software};
    \node[lane, align=right] at (-1.5,\yM) {Buffer /\\[-1pt]state};
    \foreach \y in {\yD,\yS,\yM} \draw[guide] (0,\y) -- (\W,\y);
    \draw[reclaim] (\X,3.3) -- (\X,\yM-2.1);
    \node[font=\scriptsize, text=qLabel, anchor=base east, inner sep=0pt]
      at (\X-1,2.6) {#3};
  }

  \begin{scope}
    \qpanel{(a) Outstanding device DMA}{hardware still accesses the buffer}{buffer released}
    \qband{3}{\W}{\yD}{auth}
    \node[inauth] at (\X,\yD) {active / queued descriptors};
    \node[ev] at (6,\yS) {};
    \node[inbar, anchor=west] at (8,\yS) {stop requested};
    \qband{0}{\X}{\yM}{live}
    \qband{\X}{\W}{\yM}{freed}
    \node[inbar] at (\X/2,\yM) {live};
    \node[inwhite] at (64,\yM) {freed};
    \draw[hit] (50,\yD-2.1) -- (50,\yM+2.1);
    \node[hitlbl] at (51.2,\yS) {DMA write};
  \end{scope}

  \begin{scope}[shift={(0,-26)}]
    \qpanel{(b) Outstanding completion callback}{callback acts on stale state}{state reset}
    \qband{3}{20}{\yD}{dev}
    \node[inbar] at (11.5,\yD) {transfer done};
    \qband{14}{50}{\yS}{auth}
    \node[inauth] at (\X,\yS) {callback pending};
    \qband{0}{\X}{\yM}{live}
    \qband{\X}{\W}{\yM}{reused}
    \node[inbar] at (\X/2,\yM) {previous state};
    \node[inbar] at (60,\yM) {reset / reused};
    \draw[hit] (50,\yS-2.1) -- (50,\yM+2.1);
    \node[hitlbl] at (51.2,\yS) {stale update};
  \end{scope}

  \begin{scope}[shift={(0,-52)}]
    \qpanel{(c) Outstanding software copyback}{copyback writes freed memory}{buffer freed}
    \qband{3}{24}{\yD}{dev}
    \node[inbar] at (13.5,\yD) {writes bounce slot};
    \qband{3}{50}{\yS}{auth}
    \node[inauth] at (\X,\yS) {copyback pending};
    \qband{0}{\X}{\yM}{live}
    \qband{\X}{\W}{\yM}{freed}
    \node[inbar] at (\X/2,\yM) {live};
    \node[inwhite] at (64,\yM) {freed};
    \draw[hit] (50,\yS-2.1) -- (50,\yM+2.1);
    \node[hitlbl] at (51.2,\yS) {unmap: copy};
  \end{scope}
\end{tikzpicture}
  \caption{Three DMA lifecycle failure mechanisms across hardware (a), callbacks (b), and copybacks (c).}
  \label{fig:failure-mechanisms}
\end{figure}
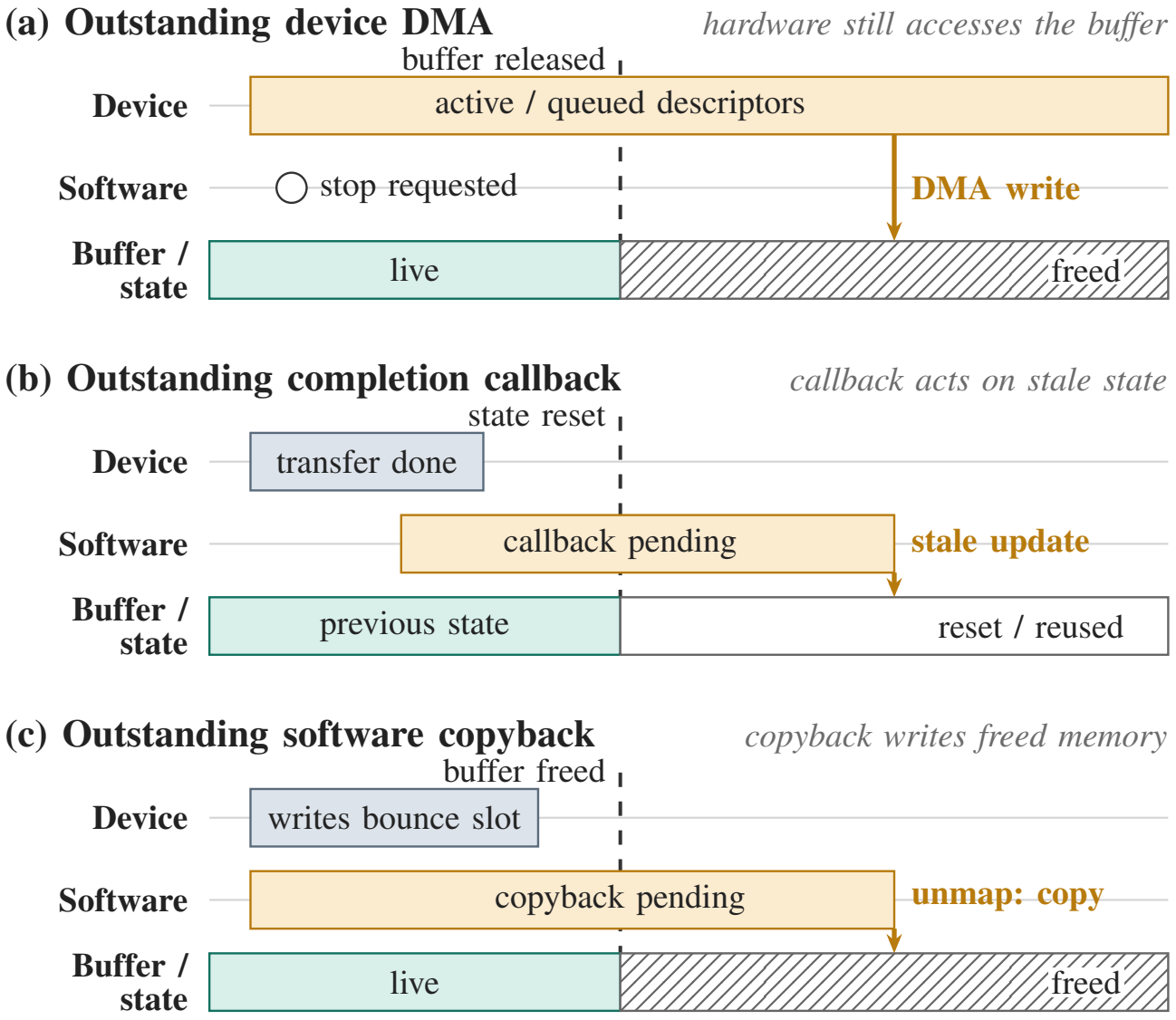

When we examined how drivers reclaim DMA buffers, we found that waiting for
the hardware transfer to finish is not enough because active or queued
transfers, completion callbacks, and bounce-buffer copybacks can each touch
the buffer at different stages of cleanup
(Figure~\ref{fig:failure-mechanisms}). A driver must therefore retire all
three before handing the buffer to a new owner.

\textbf{Incomplete DMA termination.}
\label{sec:incomplete-termination}
A driver cannot safely free a DMA buffer right after asking the controller
to stop because many stop routines return before in-flight transfers halt.
Linux's DMAengine API separates asynchronous termination, which only starts
canceling channel work, from synchronization, which waits for transfers and
callbacks to finish~\cite{linuxDmaEngine}, and stopping only the active transfer still leaves
queued descriptors ready to touch the buffer unless the driver cancels both
active and queued work before reclaiming memory.

We saw this happen in Linux's MXS I\textsuperscript{2}C driver, which
submits a linked descriptor chain to the APBX controller and waits for
completion. When that wait times out, the driver frees its DMA buffer
without stopping the chain, leaving queued descriptors that have not run yet
free to execute and write into the released memory unless the timeout path
cancels the whole chain before unmapping and freeing.

\textbf{Asynchronous completion.}
\label{sec:asynchronous-completion}
Even after a DMA transfer finishes on the hardware, its completion callback
can still wake up and modify driver state that another thread has already
reset or reused. We found this bug in Linux's Samsung UART driver, where
flushing serial output resets the transmit FIFO while an earlier transfer's
callback is still pending, so the callback subtracts the old transfer's byte
count from the freshly zeroed counter, wraps the FIFO length, and leaves the
serial port hung until we prevent callbacks from advancing bytes that a
flush has already discarded (Section~\ref{sec:samsung-case}).

\textbf{Deferred DMA mapping cleanup.}
\label{sec:deferred-mapping-cleanup}
When a device cannot address target memory directly or requires staging, the
kernel's DMA mapping layer routes the transfer through a temporary bounce
buffer such as Linux's Software I/O Translation Lookaside Buffer (SWIOTLB),
where the hardware writes incoming data into the bounce slot and the CPU
copies those bytes back into the original allocation when the driver unmaps
the address~\cite{linux_swiotlb}.

Because that CPU copyback happens at unmap, it outlives both the hardware
transfer and its completion callbacks, so freeing the original allocation
before unmapping lets the copyback overwrite memory that the allocator may
have already handed to a new owner. We found this reversed cleanup order in
Linux's SH~Mobile I\textsuperscript{2}C and SMSC9420 Ethernet drivers, where
unmapping the buffer before freeing it eliminated the use-after-free writes
that KASAN caught (Sections~\ref{sec:copyback-census}
and~\ref{sec:shmobile-case}).

\label{sec:reclamation-ownership}
Although these three bugs show up at different layers of the DMA stack, each
one happens because a driver hands a resource to a new owner while an
operation from its previous use can still touch it. To catch all of them
under one rule, we track every outstanding hardware and software operation
that can access a buffer and check whether the driver's cleanup path retires
all of them before releasing it.

\begin{figure*}[t]
  \centering
\providecolor{qEdge}{HTML}{333333}%
\providecolor{qBorder}{HTML}{666666}%
\providecolor{qLiveFill}{HTML}{FBEBCF}%
\providecolor{qLiveBorder}{HTML}{B77A0C}%
\providecolor{qRetiredFill}{HTML}{D8EFEA}%
\providecolor{qRetiredBorder}{HTML}{12715F}%
\providecolor{qModelFill}{HTML}{F1F1EF}%
\providecolor{qMuted}{HTML}{6B6B6B}%
\providecolor{qLabel}{HTML}{222222}%
\begin{tikzpicture}[
    x=0.97mm, y=1mm,
    font=\scriptsize,
    >={Stealth[length=4.2pt,width=3.4pt]},
    box/.style={draw=qBorder, line width=0.5pt, rounded corners=2.2pt,
                fill=white},
    title/.style={font=\footnotesize\bfseries, text=qLabel, anchor=north,
                  align=center, inner sep=0pt},
    body/.style={anchor=north, align=center, inner sep=0pt, text=qLabel,
                 font=\scriptsize},
    blist/.style={anchor=north west, align=left, inner sep=0pt, text=qLabel,
                  font=\scriptsize},
    note/.style={font=\scriptsize\itshape, text=qMuted, inner sep=0pt,
                 align=center},
    edge/.style={->, line width=0.5pt, draw=qEdge},
    cond/.style={edge, dashed},
    lbl/.style={font=\scriptsize, inner sep=1.2pt, text=qLabel, align=center},
    chip/.style={rounded corners=1.5pt, line width=0.5pt, minimum width=25mm,
                 minimum height=4.8mm, align=center, inner sep=0.6pt,
                 font=\scriptsize\bfseries, text=qLabel},
  ]
  \def\itm{\textcolor{qMuted}{\textbullet}~}

  \draw[draw=qBorder, line width=0.5pt, fill=white]
    (0,0) -- (18,0) -- (22,-4) -- (22,-40) -- (0,-40) -- cycle;
  \draw[draw=qBorder, line width=0.4pt] (18,0) -- (18,-4) -- (22,-4);
  \node[title] at (11,-2.2) {Driver source\\\& DMA\\contracts};
  \node[body] at (11,-16)
    {Linux / Zephyr\\drivers\\[3pt]
     DMA operations,\\buffer interfaces\\[3pt]
     provider stop\\guarantees};

  \draw[box] (27,0) rectangle (57,-17);
  \node[title] at (42,-2.2) {Automatic\\source rules};
  \node[body] at (42,-10.4) {suspicious cleanup\\orderings};
  \draw[box] (27,-23) rectangle (57,-40);
  \node[title] at (42,-25.2) {Manual\\investigation};
  \node[body] at (42,-33.4) {descriptor chains,\\callbacks, copyback};
  \node[note] at (42,-20) {complementary};

  \draw[box] (65,0) rectangle (99,-40);
  \node[title] at (82,-2.2) {Lifecycle reconstruction\\\& source validation};
  \node[blist, text width=33mm] at (66.6,-11.2)
    {\itm buffer identity \& mapping\\[2.5pt]
     \itm feasible paths \& callbacks\\[2.5pt]
     \itm provider stop guarantees};
  \node[note] at (82,-27.6)
    {manual reasoning as needed;\\not a verified\\C-to-Lean translation};

  \draw[draw=qEdge, dashed, line width=0.7pt] (103.5,3) -- (103.5,-41.5);
  \node[font=\scriptsize\bfseries, text=qLabel, anchor=north, align=center,
        inner sep=0pt, fill=white] at (103.5,-41.8) {trust\\boundary};

  \draw[box, fill=qModelFill, double=qModelFill, double distance=0.8pt,
        line width=0.45pt] (108,0) rectangle (138,-40);
  \node[title] at (123,-2.2) {Lean lifecycle\\checking};
  \node[body] at (123,-10.4) {finite models: events,\\outstanding authorities};
  \node[chip, draw=qLiveBorder, fill=qLiveFill] at (123,-21.5)
    {Modeled violation};
  \node[chip, draw=qRetiredBorder, fill=qRetiredFill, double=qRetiredFill,
        double distance=0.6pt, line width=0.4pt] at (123,-28.5)
    {Retirement established};
  \node[chip, draw=qBorder, fill=white, dashed] at (123,-35.5)
    {Unresolved};

  \draw[box] (144,0) rectangle (178,-22.5);
  \node[title] at (161,-2.2) {Finding assessment};
  \node[body] at (161,-7.2) {source-supported\\classification};
  \node[note, anchor=north] at (161,-15) {provider-dependent cases\\may remain unresolved};
  \draw[box, dashed] (144,-27.5) rectangle (178,-40);
  \node[title] at (161,-29.5) {Targeted experiments};
  \node[body] at (161,-33.6) {hardware, QEMU, KUnit;\\original vs.\ corrected};

  \draw[edge] (22,-8.5) -- (27,-8.5);
  \draw[edge] (22,-31.5) -- (27,-31.5);
  \draw[line width=0.5pt, draw=qEdge] (57,-8.5) -| (61,-20);
  \draw[line width=0.5pt, draw=qEdge] (57,-31.5) -| (61,-20);
  \draw[edge] (61,-20) -- (65,-20);
  \draw[edge] (99,-20) -- node[lbl, above, pos=0.3, fill=white] {model} (108,-20);
  \draw[edge] (138,-10.5) -- (144,-10.5);
  \draw[cond] (161,-22.5) -- node[lbl, right] {where feasible} (161,-27.5);
  \draw[edge] (82,-40) -- (82,-50) -- node[lbl, below, pos=0.55]
    {source evidence for each finding} (182,-50) -- (182,-10.5)
    -- (178,-10.5);

  \draw[decorate, decoration={brace, amplitude=3pt}, draw=qMuted,
        line width=0.4pt] (0,4.6) -- node[lbl, above=2.5pt, text=qMuted]
    {source level: discovery and reconstruction} (99,4.6);
  \draw[decorate, decoration={brace, amplitude=3pt}, draw=qMuted,
        line width=0.4pt] (108,4.6) -- node[lbl, above=2.5pt, text=qMuted]
    {model level} (138,4.6);
  \draw[decorate, decoration={brace, amplitude=3pt}, draw=qMuted,
        line width=0.4pt] (144,4.6) -- node[lbl, above=2.5pt, text=qMuted]
    {evidence for findings} (178,4.6);
\end{tikzpicture}
  \caption{QUIETUS workflow from driver source and DMA provider contracts to Lean finality checking.}
  \label{fig:source-to-model}
\end{figure*}
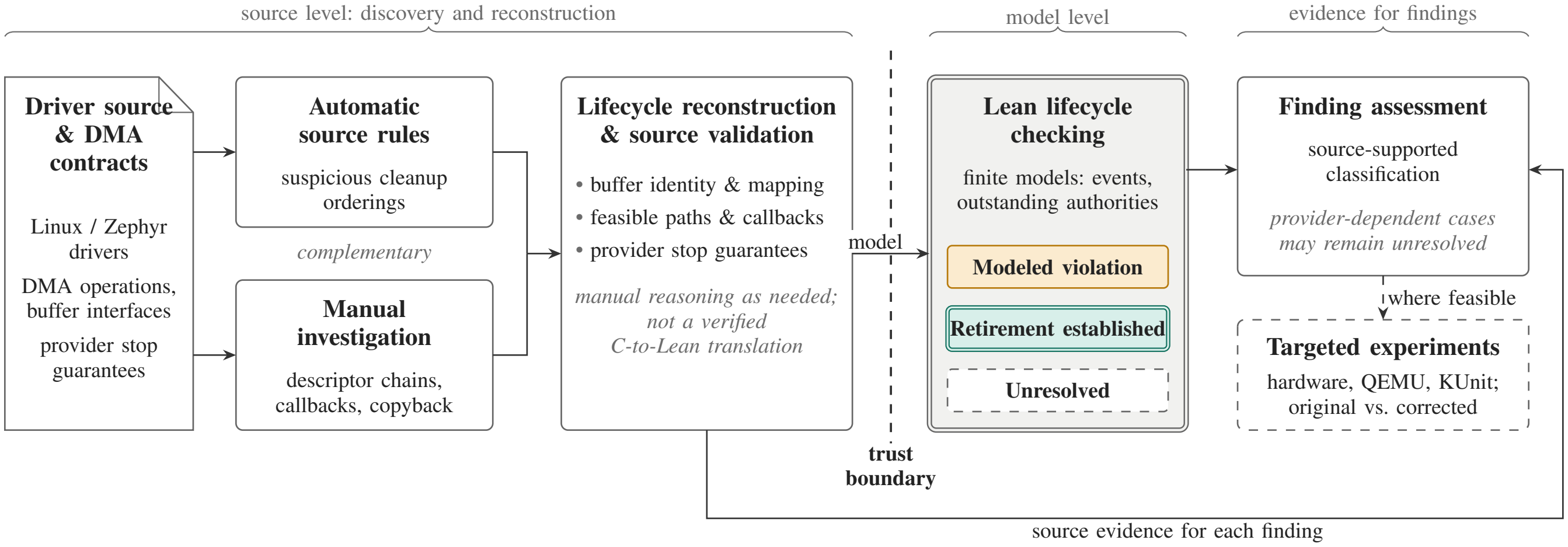

\subsection{Threat Model}
\label{sec:threat-model}

When a cleanup path leaves one of these operations active after release, the
victim is the next owner of that memory or driver state. Once the driver
frees a buffer or resets its state, a new application object or kernel
allocation can take over that resource while obeying every API rule. Our
security boundary is the ownership handoff itself, which is violated whenever
an operation from the previous use makes a conflicting access after the
resource changes hands.

We assume an attacker who cannot run kernel or firmware code, modify
drivers, or reprogram the DMA controller or IOMMU. Instead, the attacker
triggers or feeds the lingering operation through normal external inputs or
unprivileged system calls while the peripheral executes only the transfer
configured by the driver. Rogue peripherals that issue unprogrammed DMA
require IOMMU isolation~\cite{markettos2019thunderclap} and fall outside our scope, and
Section~\ref{sec:case-studies} summarizes how each runtime case crosses this
boundary without claiming control-flow hijacking.

\section{From Source to Models}
\label{sec:quietus-design}
\label{sec:source-to-model}

Instead of modeling an entire driver, we start where a buffer changes hands
and trace the DMA operations that can still touch it. By following calls and
branches from transfer setup to buffer release, we recover the buffer's
lifecycle and pass it to our checker (Section~\ref{sec:formalization}). Our
frontend extracts common DMA API patterns automatically, and we write
explicit models for more complex drivers to check the same retirement rules
(Figure~\ref{fig:source-to-model}).

\subsection{Operation Recognition and Buffer Identity}
\label{sec:operation-recognition}

We locate the DMA and memory calls in a driver using the kernel's API
signatures and check which underlying buffer each call acts on, so a cleanup
step counts only when it applies to the buffer being freed. A driver refers
to that buffer first through a CPU pointer and later through a mapped DMA
handle~\cite{linux_dma_howto}, so we trace variable assignments and helper arguments to link those
references back to the same buffer while keeping its allocation and mapping
lifetimes separate, ensuring that stopping or unmapping one transfer never
retires another.

\subsection{Lifecycle Reconstruction}
\label{sec:lifecycle-reconstruction}

Once we connect these references to the same buffer, we trace the execution
paths from DMA submission to buffer release across branches and helper
functions, turning each path into an ordered sequence of cleanup events. We
also link each transfer to its completion callback and check whether the
cleanup path waits for it to finish. If the code does not force one to run before the other, we include paths for
both orders in the model. When an indirect call or unmodeled lock prevents
us from telling how the callback and cleanup path synchronize, we leave the
callback unretired and omit the model's path-completeness flag, ensuring
that synchronization uncertainty can never produce a false safe verdict.

\begin{figure}[!b]
  \centering
\providecolor{qEdge}{HTML}{333333}%
\providecolor{qBorder}{HTML}{666666}%
\providecolor{qLiveFill}{HTML}{FBEBCF}%
\providecolor{qLiveBorder}{HTML}{B77A0C}%
\providecolor{qModelFill}{HTML}{F1F1EF}%
\providecolor{qMuted}{HTML}{6B6B6B}%
\providecolor{qLabel}{HTML}{222222}%
\begin{tikzpicture}[
    x=1mm, y=1mm,
    font=\footnotesize,
    >={Stealth[length=4.2pt,width=3.4pt]},
    block/.style={draw=qBorder, line width=0.5pt, rounded corners=2.2pt},
    head/.style={anchor=base west, font=\footnotesize\bfseries,
                 text=qLabel, inner sep=0pt},
    ln/.style={anchor=base east, font=\footnotesize\ttfamily, text=qMuted,
               inner sep=0pt},
    code/.style={anchor=base west, font=\footnotesize\ttfamily,
                 text=qLabel, inner sep=0pt},
    state/.style={draw=qLiveBorder, fill=qLiveFill, line width=0.5pt,
                  rounded corners=2.2pt, minimum height=6.4mm,
                  align=center, inner sep=1.5pt, text=qLabel},
    edge/.style={->, line width=0.5pt, draw=qEdge},
    request/.style={edge, densely dotted, line width=0.65pt},
    lbl/.style={font=\scriptsize, inner sep=1.2pt, text=qLabel,
                align=center},
  ]
  \draw[block] (0,0) rectangle (85,-27);
  \node[head] at (2.5,-4.2) {1\quad Driver operations};
  \node[anchor=base east, font=\scriptsize\itshape, text=qMuted,
        inner sep=0pt] at (82.5,-4.2) {samsung\_tty.c};
  \fill[qLiveFill] (1.2,-24.1) rectangle (83.8,-19.5);
  \draw[qLiveBorder, line width=0.9pt] (1.2,-24.1) -- (1.2,-19.5);
  \node[ln] at (13,-9.6)  {1104};
  \node[code] at (15.5,-9.6)  {rx\_addr = dma\_map\_single(...)};
  \node[ln] at (13,-14.0) {650};
  \node[code] at (15.5,-14.0) {dma\_async\_issue\_pending(rx\_chan)};
  \node[ln] at (13,-18.4) {1145};
  \node[code] at (15.5,-18.4) {dmaengine\_terminate\_all(rx\_chan)};
  \node[ln] at (13,-22.8) {1146};
  \node[code] at (15.5,-22.8) {dma\_unmap\_single(..., rx\_addr, ...)};

  \draw[edge] (42.5,-27) -- (42.5,-31);

  \draw[block] (0,-31) rectangle (85,-60);
  \node[head] at (2.5,-35.2) {2\quad Reconstructed authority lifecycle};
  \fill[qLiveFill] (6,-50.2) rectangle (79,-48.2);
  \node[anchor=west, font=\scriptsize\itshape, text=qLiveBorder,
        inner sep=0pt] at (6,-52.4) {authority outstanding};
  \node[state] (A) at (13,-43) {Active};
  \node[state] (S) at (52,-43) {Stop\\[-1pt]requested};
  \draw[request] (A) -- node[lbl, above] {request-only\\[-1pt]stop} (S);
  \draw[qLiveBorder, line width=1.6pt] (72,-38.6) -- (72,-51.4);
  \node[lbl, font=\scriptsize\bfseries, anchor=south] at (72,-38.6)
    {unmap};
  \draw[edge] (S) -- (71,-43);
  \node[font=\footnotesize\bfseries, text=qLiveBorder, inner sep=0pt]
    at (76.5,-43) {$\times$};
  \node[anchor=base, font=\scriptsize, text=qLabel, inner sep=0pt]
    at (42.5,-57.6)
    {A request-only stop does not retire the DMA authority.};

  \draw[edge] (42.5,-60) -- (42.5,-64);

  \draw[block, fill=qModelFill, double=qModelFill, double distance=0.8pt,
        line width=0.45pt] (0,-64) rectangle (85,-77);
  \node[head] at (2.5,-68.6) {3\quad Lean:
    \textsc{ModeledViolation}};
  \node[anchor=base west, font=\scriptsize, text=qLabel, inner sep=0pt]
    at (2.5,-74.6)
    {Unmap occurs while a conflicting authority remains outstanding.};
\end{tikzpicture}
  \caption{Generated lifecycle certificate for the Samsung UART receive path (\texttt{samsung\_tty.c}).}
  \label{fig:samsung-certificate}
\end{figure}
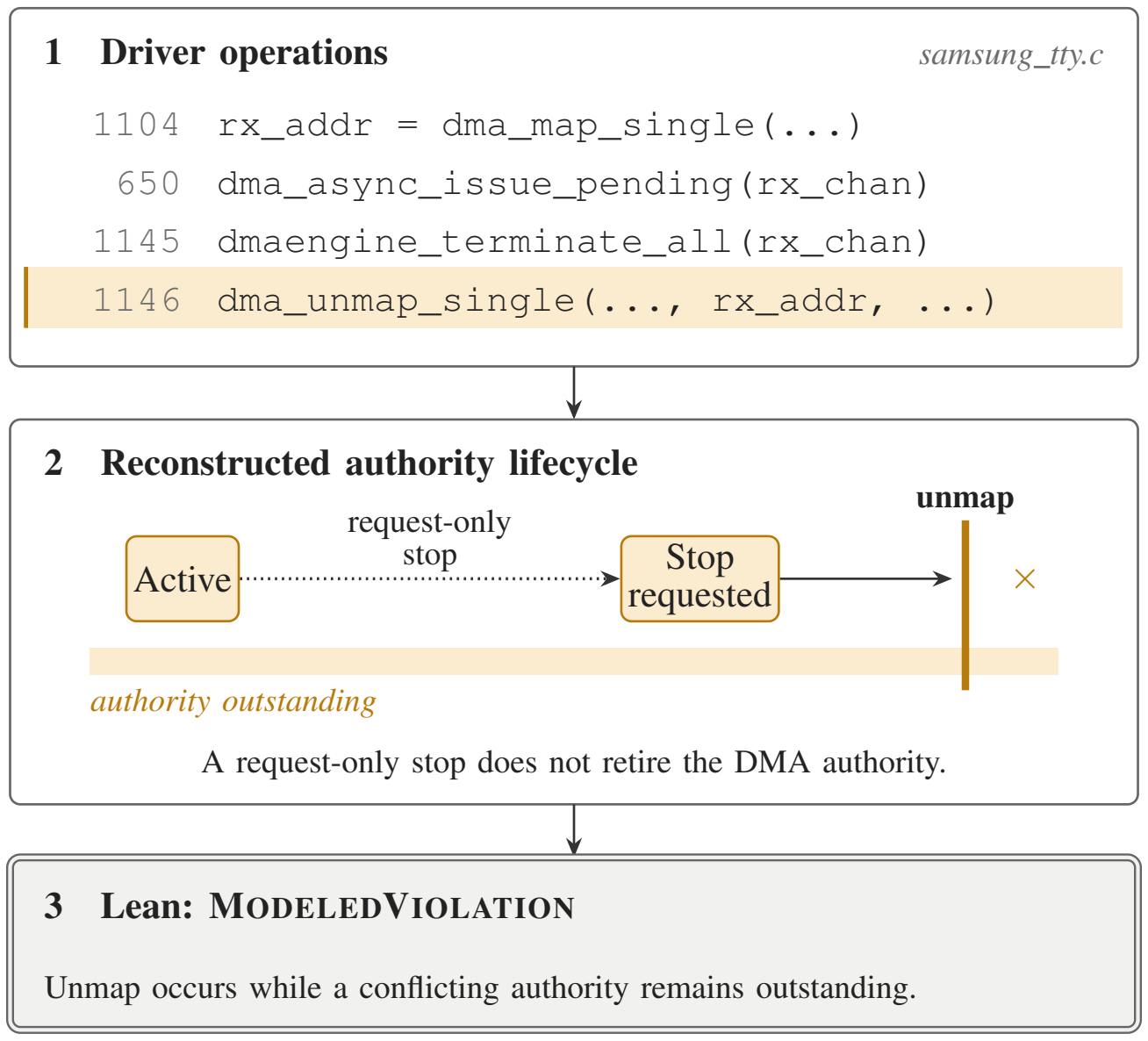

\subsection{DMA Provider Contracts}
\label{sec:provider-contracts}

The same stop call can guarantee very different things on different
hardware, so we pair each DMA controller with a \emph{retirement contract}
that states whether its stop routine waits for in-flight work to finish or
just asks the hardware to stop.

Zephyr's \texttt{dma\_stop()} API shows why this matters~\cite{zephyr_snapshot}. On older STM32
controllers the driver waits for the stream to disable, whereas on newer
STM32 variants that wait can time out while \texttt{dma\_stop()} ignores the
error and returns success, so we treat the STM32 stop guarantee as unknown,
however this does not change our STM32 UART finding since that driver frees the
buffer before calling \texttt{dma\_stop()}. By contrast, the Xilinx AXI DMA~\cite{amd2025axidma}
and Atmel SAM XDMAC~\cite{microchip2026same70} drivers simply clear an enable
bit and return while transfers may still be draining. Using this Xilinx contract, we caught
Zephyr's AXI Ethernet driver freeing buffers right after
\texttt{dma\_stop()}, and an upstream vendor reviewer has technically
confirmed the bug and is testing our patch on hardware.

\subsection{Source Validation and the Trust Boundary}
\label{sec:source-validation}

Our Lean checker evaluates lifecycle models rather than raw C code, so we
generate models automatically for recognized patterns like the Samsung
receive path in Figure~\ref{fig:samsung-certificate} and build others by
hand for descriptor chains and copybacks. In
Figure~\ref{fig:samsung-certificate}, our frontend extracts the receive DMA
calls on \texttt{rx\_chan} and \texttt{rx\_addr} (step~1), models
\texttt{dmaengine\_terminate\_all()} as a request-only stop that leaves the
transfer outstanding across \texttt{dma\_unmap\_single()} (step~2), and
passes the model to Lean, which reports a violation (step~3). While reporting
a violation takes only one bad trace, calling a handoff safe requires the
model to be marked complete and to hold under every unknown contract
outcome.

Because a model is only as good as its match to the C code, we audit every
candidate against the pinned driver source~\cite{linux_snapshot,zephyr_snapshot}
before counting it as a finding. Each modeled event carries a file-and-line
anchor at the pinned revision that a script automatically rechecks. Our
manual source review then checks four things, verifying that the DMA
operations and the release act on the same buffer, that the modeled event
order can actually occur along a reachable path, that each cited controller
guarantee matches the provider's implementation, and that any completeness
flags for the modeled operations and paths hold in the driver. Those
completeness flags record our source-review conclusions rather than facts
proved from C. A Lean-checked certificate can therefore still rest on an
unsupported source assumption, such as when a caller waits for DMA outside
the analyzed function or a stop call belongs to a different transfer. Lean
verifies what follows from the model's premises, while our source review
establishes whether those premises accurately describe the driver, which is
why our manual review in Section~\ref{sec:detection-effectiveness} rejected
six certified sites as false positives and why every counted finding
combines a kernel-checked model verdict with source evidence for its
premises.

\section{Authority Set Finality}
\label{sec:methodology}
\label{sec:formalization}

We define finality in a single Lean operational semantics and prove our
executable checker sound against it, so every verdict guarantee in this
paper is a theorem over our formalization and its supplied models.

\subsection{Operational Semantics}
\label{sec:authority-lifecycles}

Our semantics tracks memory \emph{regions} and access \emph{authorities}.
Each region represents a buffer or piece of driver state and records who
currently owns it and whether the new owner expects exclusive access or
read-only sharing. Each authority represents an operation that was given
access to that region during a specific ownership epoch. Depending on what
part of the driver performs the access, an authority can be a hardware DMA
transfer (\emph{device} authority), a scheduled completion callback
(\emph{software} authority), or a bounce-buffer copyback that writes to the
original buffer when unmapped (\emph{finalizer} authority).

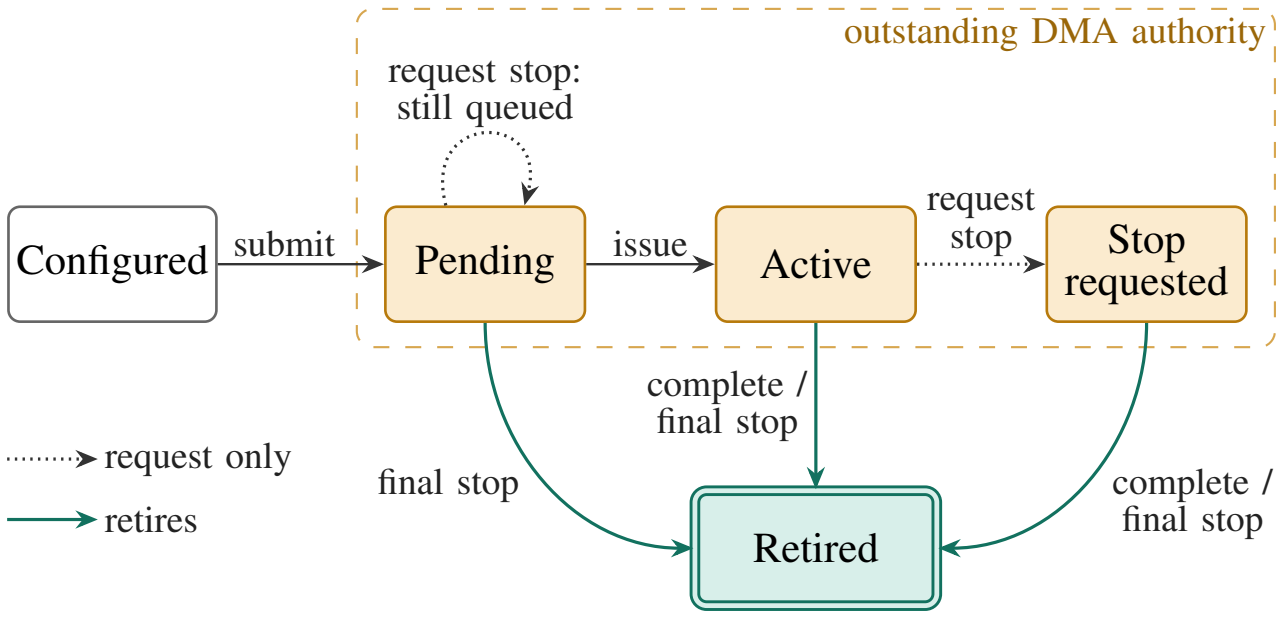
\begin{figure}[t]
  \centering
\providecolor{qEdge}{HTML}{333333}
\providecolor{qBorder}{HTML}{666666}
\providecolor{qLiveFill}{HTML}{FBEBCF}
\providecolor{qLiveBorder}{HTML}{B77A0C}
\providecolor{qRetiredFill}{HTML}{D8EFEA}
\providecolor{qRetiredBorder}{HTML}{12715F}
\providecolor{qRegion}{HTML}{D7A64F}
\providecolor{qRegionText}{HTML}{9A6608}
\providecolor{qLabel}{HTML}{222222}
\begin{tikzpicture}[
    font=\footnotesize,
    >={Stealth[length=4.2pt,width=3.4pt]},
    state/.style={draw=qBorder, line width=0.5pt, rounded corners=2.2pt,
                  minimum width=13.2mm, minimum height=7.6mm, align=center,
                  inner sep=1.5pt},
    capable/.style={state, draw=qLiveBorder, fill=qLiveFill},
    retired/.style={state, double=qRetiredFill, double distance=0.9pt,
                    draw=qRetiredBorder, line width=0.55pt, fill=qRetiredFill,
                    minimum width=16mm},
    edge/.style={->, line width=0.45pt, draw=qEdge},
    request/.style={edge, densely dotted, line width=0.6pt},
    final/.style={edge, draw=qRetiredBorder, line width=0.6pt},
    lbl/.style={font=\scriptsize, inner sep=1.3pt, align=center, text=qLabel},
  ]
  \node[state]   (C) {Configured};
  \node[capable, right=11mm of C] (P) {Pending};
  \node[capable, right=8.5mm of P] (A) {Active};
  \node[capable, right=8.5mm of A] (S) {Stop\\[-1pt]requested};
  \node[retired, below=11mm of A]  (R) {Retired};

  \draw[edge] (C) -- node[lbl, above, pos=0.4] {submit} (P);
  \draw[edge] (P) -- node[lbl, above] {issue} (A);
  \draw[request] (A) -- node[lbl, above] {request\\[-1pt]stop} (S);

  \draw[request] ([xshift=-2.6mm]P.north) .. controls +(105:6.5mm) and +(75:6.5mm) ..
      node[lbl, above, inner sep=1pt] {request stop:\\[-1pt]still queued} ([xshift=2.6mm]P.north);

  \draw[final] (P.south) to[out=-90, in=180]
      node[lbl, below left, pos=0.42] {final stop} (R.west);
  \draw[final] (A) -- node[lbl, left, pos=0.5] {complete /\\[-1pt]final stop} (R);
  \draw[final] (S.south) to[out=-90, in=0]
      node[lbl, below right, pos=0.42] {complete /\\[-1pt]final stop} (R.east);

  \draw[request] ([yshift=-9mm]C.south west) -- ++(6mm,0)
      node[lbl, right, inner sep=1pt] {request only};
  \draw[final] ([yshift=-13mm]C.south west) -- ++(6mm,0)
      node[lbl, right, inner sep=1pt, text=qLabel] {retires};

  \begin{scope}[on background layer]
    \node[draw=qRegion, dashed, line width=0.4pt, rounded corners=3pt,
          inner xsep=1.8mm, inner ysep=1.6mm, fit={(P) (A) (S) ([yshift=11.4mm]P.north)},
          label={[lbl, text=qRegionText, anchor=north east, inner sep=1.6pt]north east:outstanding DMA authority}] {};
  \end{scope}
\end{tikzpicture}
  \caption{Authority lifecycle phases, showing request-only stops (dotted) versus final retirement (solid teal).}
  \label{fig:authority-lifecycle}
\end{figure}

Each hardware transfer or completion callback moves through the lifecycle
phases shown in Figure~\ref{fig:authority-lifecycle}. An operation is
\emph{configured} when the driver prepares it, \emph{pending} once the
driver submits it to a channel or queue, and \emph{live} while it executes.
If the driver calls a stop routine that does not wait for the transfer to
halt, a live operation moves to \emph{stop requested}, where it can still
touch memory while any configured or pending work stays queued behind it. An
operation reaches \emph{retired} and loses access to the buffer only when it
finishes normally or when the driver calls a stop routine that waits for a
complete halt.

As a driver executes, its DMA and memory calls step these operations through
their phases, trigger bounce-buffer copybacks when a mapping is unmapped,
and \emph{publish} a buffer to a new owner by advancing its ownership epoch.
In our semantics, an operation can read or write the buffer while it is live
or stop requested, and any configured or pending operation can still advance
and run later, whereas a bounce-buffer copyback writes to the original
buffer at the moment of unmap. We model a driver execution as a sequence of
these steps from the initial state and implement a deterministic transition
function in Lean that we prove sound and complete for this operational step
relation.

\subsection{The Finality Property}
\label{sec:reasoning-outstanding}
\label{sec:finality-property}

Once a driver publishes a buffer to a new owner, any later read or write by
an operation from an earlier ownership epoch is \emph{stale} if it conflicts
with how the buffer was handed off. Handing off a buffer for exclusive reuse
conflicts with both reads and writes, whereas handing it off for read-only
sharing conflicts only with writes. We call a handoff of region $R$ in mode
$m$ \emph{final} when every operation on $R$ that has not yet retired can
make only non-conflicting accesses.
\begin{equation}
\label{eq:authority-set-finality}
\begin{aligned}
\operatorname{Final}(s,R,m) \iff{}& \forall a,\; \mathit{region}(a)=R \land \neg\mathit{retired}(a)\\
&\Rightarrow \neg\operatorname{Conflicts}(m,\mathit{access}(a)).
\end{aligned}
\end{equation}
Because this rule checks hardware transfers, completion callbacks, and
bounce-buffer copybacks together, it catches lingering software operations
that a hardware-only check would miss (Section~\ref{sec:case-studies}).

We prove in Lean that this finality condition is both sufficient and
necessary to prevent stale accesses in our semantics. Whenever every buffer
handoff in a run is final, no operation from an earlier epoch can touch the
new owner's memory in a conflicting way. Conversely, under the epoch
invariant, our necessity theorem states that a publication is final if and
only if no continuation after it without another publication performs a
stale access, and whenever finality fails, our checker constructs an
executable witness of at most three steps that performs that stale access.

Because our semantics abstracts each operation by its permitted accesses
rather than modeling the conditional logic inside a callback, this
equivalence holds over the authority abstraction. An executable stale-access
witness therefore identifies behavior permitted by that abstraction, whereas
a driver that leaves a callback scheduled across a handoff and uses a state
guard to block its access requires a separate driver invariant to prove
safety, as we show for Samsung's UART driver in
Section~\ref{sec:samsung-case}.

\begin{algorithm}[t]
\caption{Checking finality at a publication site}
\label{alg:finality-check}
\begin{algorithmic}[1]
\Require Model $M$ (paths, contracts, completeness flags), site $d$
\Ensure Verdict
\State $\mathcal{R} \gets$ all assignments to $M$'s unknown contracts
\If{$\exists \pi:\ \forall\rho\in\mathcal{R}:\ \mathit{Violates}(d,\rho,\pi)$}
  \State \Return \textsc{Violation}$(\pi)$
\EndIf
\If{$M$ is not marked complete for authorities and paths}
  \State \Return \textsc{Unresolved}(\textit{incomplete})
\EndIf
\If{$\exists \pi,\rho:\ \neg\mathit{Executes}(\rho,\pi)$}
  \State \Return \textsc{Unresolved}(\textit{infeasible})
\EndIf
\If{$\exists \pi,\rho:\ \mathit{Violates}(d,\rho,\pi)$}
  \State \Return \textsc{Unresolved}(\textit{contract-dependent})
\EndIf
\If{$\exists \pi,\rho:\ \neg\mathit{SafeAt}(d,\rho,\pi)$}
  \State \Return \textsc{Unresolved}(\textit{other site})
\EndIf
\If{$\exists \pi:\ \pi$ publishes $d$}
  \State \Return \textsc{Established}
\EndIf
\State \Return \textsc{Unreachable}
\end{algorithmic}
\end{algorithm}

\subsection{The Checker and Verdict Guarantees}
\label{sec:finality-checking}
\label{sec:machine-checked-guarantees}
\label{sec:lean-implementation}

Each driver model gives our checker the execution paths leading up to a
buffer release along with the controller's cleanup guarantees, such as
whether a stop call waits for hardware to halt and whether unmapping copies
data from a bounce buffer. If the controller's code clearly guarantees a
complete stop, we record that in the model, and if the hardware behavior is
unclear from the code, we leave that guarantee as unknown. During our source
review, we also mark whether the model captures all operations on the buffer
and all paths that release it.

For a model with $k$ unknown hardware guarantees,
Algorithm~\ref{alg:finality-check} enumerates all $2^k$ boolean assignments
and executes each supplied finite path from start to finish. Because each
path is finite, execution terminates structurally without an exploration
bound, and we prove a coverage theorem showing that every total contract
resolution consistent with the known guarantees behaves like one of these
enumerated assignments when we run this decision procedure inside the Lean
kernel.

When the checker finds a path $\pi$ that leaves a conflicting authority
outstanding at $d$ across every outcome of the unknown hardware guarantees,
it reports \textsc{Violation}$(\pi)$ along with a concrete trace showing the
stale access, even if the model covers only part of the driver. By contrast,
the checker reports \textsc{Established} only when a complete
model has every path execute cleanly without an earlier violation, retires
all conflicting authorities on every path that reaches $d$ across all
hardware outcomes, and includes at least one path to $d$. If a complete
model meets those same execution requirements but has no path that reaches
$d$, the checker reports \textsc{Unreachable}.

If the checker cannot prove either a definite bug or a safe handoff, it
returns \textsc{Unresolved} and explains why, such as when the model is
incomplete, a path cannot execute, an earlier handoff on the path already
failed, or the bug depends on an unknown hardware guarantee. Missing
information therefore never turns into a false claim of safety. All of our
proofs rely only on Lean's standard axioms~\cite{lean_proof_validation}, while applying a model verdict
to a real C driver depends on our source review of the driver's paths and
controller guarantees (Section~\ref{sec:source-validation}).

\section{Case Studies and Runtime Validation}
\label{sec:case-studies}
\label{sec:evaluation-experiments}

To show how these hardware transfers, completion callbacks, and
bounce-buffer copybacks behave in real drivers, we examine one Zephyr driver
and four Linux drivers in detail. Table~\ref{tab:threat-cases} summarizes the
threat model and observed runtime impact for each reproduced case.

\begin{table*}[t]
\centering
\caption{Threat model summary and runtime impact for each reproduced case.}
\label{tab:threat-cases}
\footnotesize
\setlength{\tabcolsep}{3pt}
\begin{tabularx}{\textwidth}{@{}>{\raggedright\arraybackslash}p{0.14\textwidth}
    >{\raggedright\arraybackslash}X
    >{\raggedright\arraybackslash}X
    >{\raggedright\arraybackslash}X
    >{\raggedright\arraybackslash}X
    >{\raggedright\arraybackslash}X@{}}
\toprule
\textbf{Case} & \textbf{Attacker input} &
  \textbf{Configuration} & \textbf{Victim action} &
  \textbf{Boundary crossed} & \textbf{Demonstrated impact}\\
\midrule
STM32 UART (QF30) & UART peer sends bytes during release &
  Async DMA RX; buffer reused before stop &
  Application reallocates buffer & MCU application heap &
  Cross-owner byte overwrite (28/200 no wait, 500/500 held; 0/700 fixed)\\
\addlinespace[2pt]
SH Mobile I\textsuperscript{2}C (QF22) & I\textsuperscript{2}C target delays response to trigger timeout &
  DMA read with SWIOTLB bouncing &
  Kernel reallocates freed buffer & Kernel slab heap &
  KASAN use-after-free (50/50); canary overwrite (50/50 vs.\ 0/50 fixed)\\
\addlinespace[2pt]
Samsung UART (QF17) & Local process calls write, flush, and \texttt{tcflow} &
  TX DMA on PL330 &
  Subsequent serial write & Driver TX FIFO state &
  Serial port hang in \texttt{tcdrain()} (10/40 orig.; v2 3/10; v3 0/80)\\
\addlinespace[2pt]
SMSC9420 (census) & Network peer sends frames during teardown &
  RX buffers above 32-bit mask without IOMMU (SWIOTLB) &
  Kernel reuses freed \texttt{skb} & Kernel slab heap &
  KASAN use-after-free on copyback (20/20 vs.\ 0/20 fixed)\\
\bottomrule
\end{tabularx}
\end{table*}

\subsection{STM32 UART}
\label{sec:stm32-case}

As we saw in Section~\ref{sec:motivating-example}, Zephyr's STM32 UART
driver fires the application's release callback before stopping DMA, which
our checker flags because the receive transfer is still live when the buffer
changes hands. We reproduced this bug on a NUCLEO-F446RE board wired to a
Raspberry Pi UART peer, using a single-block pool so that freeing the buffer
in the callback and allocating a new object always reuses the same address.
To synchronize the two boards in each trial, the Raspberry Pi first sends an
8-byte starter message and pauses, and after the serial line stays quiet for
2\,ms, the STM32 application disables reception and triggers the buffer
release. When the Raspberry Pi sent 16 chosen bytes 2770\,$\mu$s after that
starter message (a delay chosen from a timing sweep) with no artificial wait
in the callback, the still-running DMA transfer overwrote the new object in
28 of 200 runs, whereas our patched driver stopped DMA first and had zero
overwrites across 200 runs. When we widened the callback window with a busy wait, all 16 bytes overwrote
the new object on every run of the original driver across 200 runs at 2\,ms,
200 runs at 10\,ms, and 100 runs at 100\,ms, while our patched driver had
zero overwrites across the same number of runs at each delay.

\textbf{Trial accounting and trace.} To verify that these overwrites
happened during the premature release window, we snapshot the newly
allocated object and the DMA registers inside the callback and again right
after \texttt{dma\_stop()}. In 28 of the 200 runs, we observed the live DMA
stream advance after the release callback and overwrite a clean byte in the
new object before \texttt{dma\_stop()} halted the channel (excluding two
additional runs where the baseline byte already matched the peer's byte).
Because our callback also logs DMA registers and toggles a GPIO pin (timed
at 10\,$\mu$s), this instrumentation adds a few tens of microseconds to the
callback window. One recorded execution makes this causal chain concrete. In
attempt~17 of the original driver, the DMA stream was still enabled at the
release callback with 56 transfers remaining, and the application
reallocated the freed block and initialized byte~8 of the new object to
\texttt{0x44}. When the callback returned, the stream was still enabled and
the new object was unchanged, but after \texttt{dma\_stop()} finished, 55
transfers remained and byte~8 held the peer's chosen \texttt{0xd0}, showing
that the write landed after the callback returned but before termination
finished. In the corresponding run of our patched driver, the stream was
already idle at the callback, the transfer count stayed at 56, and the new
object remained unchanged.

\subsection{SH Mobile I\textsuperscript{2}C}
\label{sec:shmobile-case}

\begin{figure*}[!t]
  \centering
\providecolor{qEdge}{HTML}{333333}%
\providecolor{qBorder}{HTML}{666666}%
\providecolor{qLiveFill}{HTML}{FBEBCF}%
\providecolor{qLiveBorder}{HTML}{B77A0C}%
\providecolor{qRetiredFill}{HTML}{D8EFEA}%
\providecolor{qRetiredBorder}{HTML}{12715F}%
\providecolor{qDevFill}{HTML}{DCE3EA}%
\providecolor{qDevBorder}{HTML}{5B6B7B}%
\providecolor{qMuted}{HTML}{6B6B6B}%
\providecolor{qLabel}{HTML}{222222}%
\providecolor{qGuide}{HTML}{D4D4D4}%
\begin{tikzpicture}[
    x=1mm, y=1mm,
    font=\scriptsize,
    >={Stealth[length=4pt,width=3.2pt]},
    lane/.style={font=\scriptsize\bfseries, text=qLabel, anchor=east,
                 align=right, inner sep=0pt},
    guide/.style={draw=qGuide, line width=0.4pt},
    ev/.style={circle, draw=qEdge, fill=white, line width=0.45pt,
               inner sep=0pt, minimum size=3.6mm, font=\scriptsize\bfseries},
    evbad/.style={ev, draw=qLiveBorder, fill=qLiveFill, line width=0.7pt},
    evgood/.style={ev, draw=qRetiredBorder, fill=qRetiredFill,
                   line width=0.7pt},
    evlbl/.style={font=\scriptsize, text=qLabel, anchor=south, align=center,
                  inner sep=0pt},
    dev/.style={draw=qDevBorder, fill=qDevFill, line width=0.45pt},
    auth/.style={draw=qLiveBorder, fill=qLiveFill, line width=0.45pt},
    live/.style={draw=qRetiredBorder, fill=qRetiredFill, line width=0.45pt},
    freed/.style={draw=qBorder, line width=0.45pt, fill=white,
                  postaction={pattern=north east lines, pattern color=qBorder}},
    neutral/.style={draw=qBorder, fill=white, line width=0.45pt},
    inbar/.style={font=\scriptsize, text=qLabel, inner sep=0pt},
    write/.style={->, line width=0.55pt, draw=qDevBorder},
    copybad/.style={->, line width=1.1pt, draw=qLiveBorder},
    copygood/.style={->, line width=1.1pt, draw=qRetiredBorder},
    rel/.style={draw=qMuted, densely dotted, line width=0.5pt},
    title/.style={font=\footnotesize\bfseries, text=qLabel, anchor=west,
                  inner sep=0pt},
  ]
  \def\yD{0}\def\yM{-8}\def\yB{-16}\def\yC{-24}\def\yR{-32}
  \newcommand{\band}[4]{\draw[#4] (#1,#3+2.3) rectangle (#2,#3-2.3);}

  \node[lane] at (19,\yD) {Driver};
  \node[lane] at (19,\yM) {Device DMA};
  \node[lane] at (19,\yB) {Bounce slot\\[-1pt]\scriptsize\mdseries (SWIOTLB)};
  \node[lane] at (19,\yC) {SWIOTLB\\[-1pt]copyback};
  \node[lane] at (19,\yR) {RX buffer\\[-1pt]\scriptsize\mdseries\texttt{dma\_buf}};

  \begin{scope}[shift={(21,0)}]
    \node[title] at (0,12.5) {(a) Original: free before unmap};
    \foreach \y in {\yD,\yM,\yB,\yC,\yR} \draw[guide] (0,\y) -- (75,\y);

    \draw[rel] (33,\yD) -- (33,\yR-2.3);

    \band{5}{47}{\yM}{dev}
    \node[inbar] at (26,\yM) {device writes to bounce slot};
    \draw[write] (12,\yM-2.3) -- (12,\yB+2.3);

    \band{12}{61}{\yB}{neutral}
    \node[inbar] at (36.5,\yB) {received data};

    \band{5}{61}{\yC}{auth}
    \node[inbar] at (33,\yC) {pending copyback: software write authority};

    \band{0}{33}{\yR}{live}
    \node[inbar] at (16.5,\yR) {live, owned by driver};
    \band{33}{75}{\yR}{freed}
    \node[inbar, fill=white, inner sep=0.6pt] at (68,\yR) {freed};

    \draw[copybad] (61,\yB-2.3) -- (61,\yR+2.3);

    \node[ev]    (a1) at (5,\yD)  {1};
    \node[ev]    (a2) at (19,\yD) {2};
    \node[evbad] (a3) at (33,\yD) {3};
    \node[ev]    (a4) at (47,\yD) {4};
    \node[ev]    (a5) at (61,\yD) {5};
    \node[evlbl] at (5,\yD+2.8)  {map,\\start RX};
    \node[evlbl] at (19,\yD+2.8) {wait\\times out};
    \node[evlbl, text=qLiveBorder, font=\scriptsize\bfseries]
      at (33,\yD+2.8) {free\\\texttt{dma\_buf}};
    \node[evlbl] at (47,\yD+2.8) {terminate\\DMA (sync)};
    \node[evlbl] at (61,\yD+2.8) {unmap\\(copyback)};

    \node[draw=qLiveBorder, fill=qLiveFill, line width=0.9pt,
          rounded corners=1.5pt, font=\scriptsize\bfseries, align=center,
          inner sep=1.4pt, anchor=north east] (bad) at (75,\yR-4.6)
      {copy back into freed memory};
    \draw[qLiveBorder, line width=0.6pt] (61,\yR-2.3) -- (61,\yR-4.6);
    \node[font=\scriptsize\itshape, text=qMuted, anchor=north west,
          align=left, inner sep=0pt] at (0,\yR-5)
      {buffer reclaimed while the\\copyback is still pending};
  \end{scope}

  \begin{scope}[shift={(101,0)}]
    \node[title] at (0,12.5) {(b) Safe: unmap before free};
    \foreach \y in {\yD,\yM,\yB,\yC,\yR} \draw[guide] (0,\y) -- (75,\y);

    \draw[rel] (61,\yD) -- (61,\yR-2.3);

    \band{5}{33}{\yM}{dev}
    \node[inbar] at (19,\yM) {device writes};
    \draw[write] (12,\yM-2.3) -- (12,\yB+2.3);

    \band{12}{47}{\yB}{neutral}
    \node[inbar] at (29.5,\yB) {received data};

    \band{5}{47}{\yC}{auth}
    \node[inbar] at (26,\yC) {pending copyback};
    \node[font=\scriptsize, text=qRetiredBorder, anchor=west, inner sep=0pt]
      at (48.4,\yC) {retired};

    \band{0}{61}{\yR}{live}
    \node[inbar] at (30.5,\yR) {live, owned by driver};
    \band{61}{75}{\yR}{freed}
    \node[inbar, fill=white, inner sep=0.6pt] at (68,\yR) {freed};

    \draw[copygood] (47,\yB-2.3) -- (47,\yR+2.3);

    \node[ev]     (b1) at (5,\yD)  {1};
    \node[ev]     (b2) at (19,\yD) {2};
    \node[ev]     (b3) at (33,\yD) {3};
    \node[ev]     (b4) at (47,\yD) {4};
    \node[evgood] (b5) at (61,\yD) {5};
    \node[evlbl] at (5,\yD+2.8)  {map,\\start RX};
    \node[evlbl] at (19,\yD+2.8) {wait\\times out};
    \node[evlbl] at (33,\yD+2.8) {terminate\\DMA (sync)};
    \node[evlbl] at (47,\yD+2.8) {unmap\\(copyback)};
    \node[evlbl, text=qRetiredBorder, font=\scriptsize\bfseries]
      at (61,\yD+2.8) {free\\\texttt{dma\_buf}};

    \node[draw=qRetiredBorder, fill=qRetiredFill, double=qRetiredFill,
          double distance=0.7pt, line width=0.5pt, rounded corners=1.5pt,
          font=\scriptsize\bfseries, align=center, inner sep=1.4pt,
          anchor=north east] at (75,\yR-4.6)
      {safe release after unmap};
    \node[font=\scriptsize\itshape, text=qMuted, anchor=north west,
          align=left, inner sep=0pt] at (0,\yR-5)
      {copyback lands in live memory;\\all authorities retired at release};
  \end{scope}
\end{tikzpicture}
  \caption{SH~Mobile I\textsuperscript{2}C receive timeout with SWIOTLB bouncing before (a) and after (b) our fix.}
  \label{fig:shmobile-swiotlb}
\end{figure*}
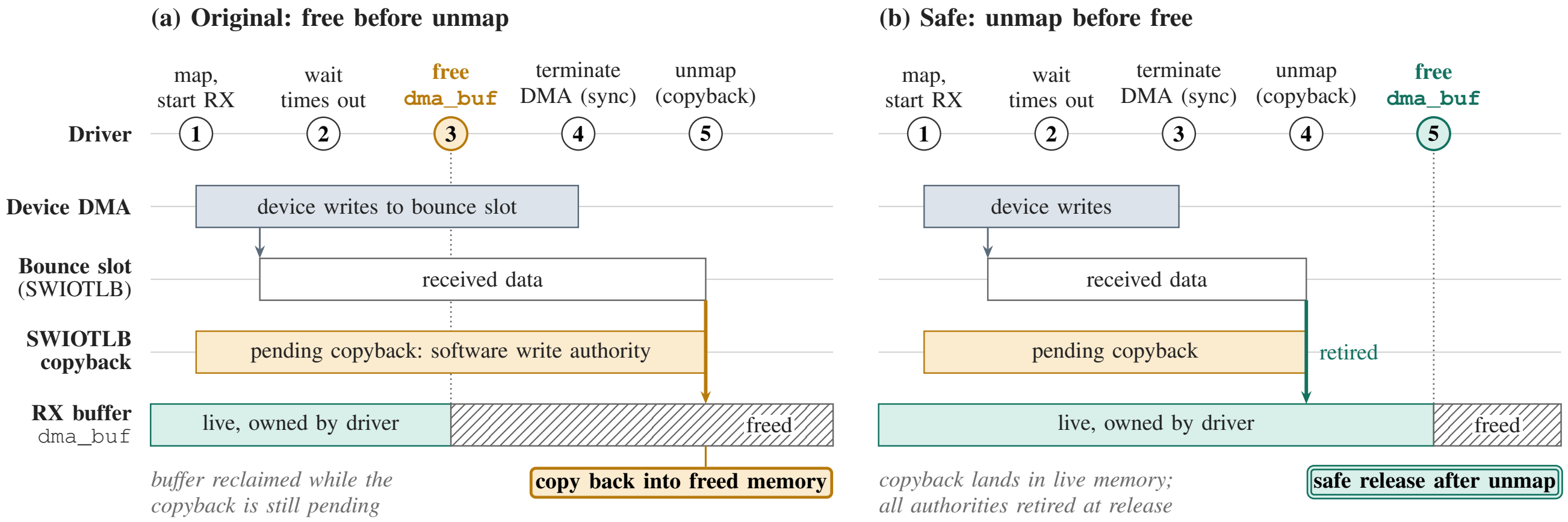

When a receive transfer times out in the SH~Mobile I\textsuperscript{2}C
driver (Figure~\ref{fig:shmobile-swiotlb}(a)), the driver starts receive DMA
into a SWIOTLB bounce slot (step~1), hits a timeout (step~2), and frees its
temporary buffer \texttt{dma\_buf} (step~3) before terminating DMA (step~4)
and unmapping the address (step~5), causing the unmap copyback to write
received bytes into freed memory. We fix this bug in
Figure~\ref{fig:shmobile-swiotlb}(b) by terminating DMA (step~3) and
unmapping the buffer (step~4) before freeing \texttt{dma\_buf} (step~5),
ensuring the SWIOTLB copyback finishes while the driver still owns the
memory. In our model, we track the SWIOTLB copyback on the original buffer
separately from the hardware transfer on the bounce slot, so stopping the
DMA channel retires the hardware transfer while leaving the copyback active
until unmap. Because the unpatched driver frees the buffer before unmapping,
our checker reports a finality violation with the later copyback write as
its witness, even though a hardware-only check sees no active device
transfer on the original buffer. When we invoked the driver's production
cleanup function in arm64 QEMU~\cite{bellard2005qemu}/KUnit with a simulated
DMA channel and timeout and forced SWIOTLB bouncing,
KASAN~\cite{linuxKasan} caught the unmap call writing into freed memory in
all 50 runs. To confirm in a separate non-KASAN build that this late
copyback can corrupt a new owner's data, we immediately reallocated the
freed buffer and filled it with a known pattern, where the unpatched unmap
call overwrote the new object's bytes in all 50 runs and our patched driver
left the new object intact in all 50 runs.

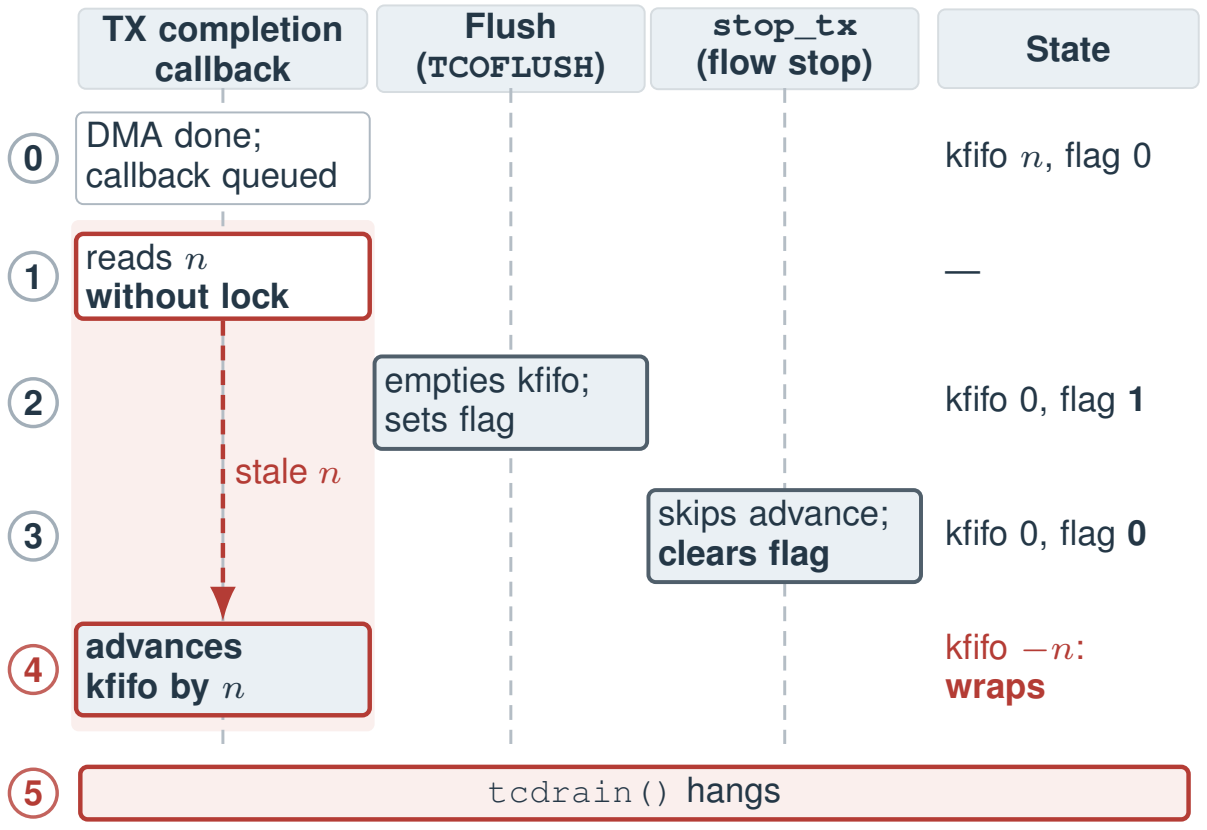
\begin{figure}[!b]
  \centering
  \resizebox{\columnwidth}{!}{
\definecolor{qink}{HTML}{243746}
\definecolor{qmuted}{HTML}{8B9AA6}
\definecolor{qlight}{HTML}{EAF0F4}
\definecolor{qbad}{HTML}{B43C35}
\definecolor{qbadbg}{HTML}{FAEFED}
\begin{tikzpicture}[x=1cm,y=1cm,>=Latex,font=\sffamily\scriptsize,
  lane/.style={densely dashed,draw=qmuted!65,line width=.6pt},
  header/.style={draw=qmuted!35,fill=qlight,rounded corners=1.5pt,
    minimum height=.56cm,align=center,font=\sffamily\scriptsize\bfseries,
    text=qink,text width=#1,inner sep=1.5pt},
  act/.style={draw=qmuted!70,fill=white,rounded corners=1.5pt,align=left,
    inner sep=2pt,text width=#1,text=qink},
  locked/.style={act=#1,fill=qlight,draw=qink!80,line width=.8pt},
  badact/.style={act=#1,fill=white,draw=qbad,line width=.9pt},
  badlocked/.style={act=#1,fill=qlight,draw=qbad,line width=.9pt},
  state/.style={align=left,inner sep=1pt,text width=1.75cm,text=qink},
  numlabel/.style={circle,draw=qmuted!80,fill=white,text=qink,
    minimum size=.34cm,inner sep=0pt,font=\sffamily\scriptsize\bfseries,
    line width=.7pt},
  badnum/.style={numlabel,draw=qbad!80,text=qbad}]

\node[header=1.95cm] at (1.40,0) {TX completion callback};
\node[header=1.80cm] at (3.45,0) {Flush\\(\texttt{TCOFLUSH})};
\node[header=1.80cm] at (5.40,0) {\texttt{stop\_tx}\\(flow stop)};
\node[header=1.75cm] at (7.42,0) {State};
\foreach \x in {1.40,3.45,5.40} \draw[lane] (\x,-.28) -- (\x,-4.95);

\begin{scope}[on background layer]
  \fill[qbadbg,rounded corners=1.5pt] (.32,-1.22) rectangle (2.48,-4.86);
\end{scope}

\node[numlabel] at (.05,-.78) {0};
\node[act=1.95cm] at (1.40,-.78) {DMA done;\\callback queued};
\node[state] at (7.42,-.78) {kfifo $n$, flag 0};

\node[numlabel] at (.05,-1.62) {1};
\node[badact=1.95cm] (read) at (1.40,-1.62) {reads $n$\\\textbf{without lock}};
\node[state] at (7.42,-1.62) {---};

\node[numlabel] at (.05,-2.52) {2};
\node[locked=1.80cm] at (3.45,-2.52) {empties kfifo;\\sets flag};
\node[state] at (7.42,-2.52) {kfifo 0, flag \textbf{1}};

\node[numlabel] at (.05,-3.47) {3};
\node[locked=1.80cm] at (5.40,-3.47) {skips advance;\\\textbf{clears flag}};
\node[state] at (7.42,-3.47) {kfifo 0, flag \textbf{0}};

\node[badnum] at (.05,-4.42) {4};
\node[badlocked=1.95cm] (adv) at (1.40,-4.42) {\textbf{advances\\kfifo by $n$}};
\node[state,text=qbad] at (7.42,-4.42) {kfifo $-n$: \textbf{wraps}};

\draw[-Latex,line width=.9pt,draw=qbad,densely dashed]
  (read.south) -- node[right=1pt,fill=qbadbg,inner sep=1pt,text=qbad]
  {stale $n$} (adv.north);

\node[badnum] at (.05,-5.30) {5};
\node[badact=7.75cm,align=center,fill=qbadbg] at (4.33,-5.30)
  {\texttt{tcdrain()} hangs};

\end{tikzpicture}}
  \caption{How a concurrent flush and flow-control stop break our v2 Samsung UART repair (QF17); blue boxes hold the port lock.}
  \label{fig:samsung-txflush-race}
\end{figure}

\subsection{Samsung UART}
\label{sec:samsung-case}

Samsung's serial transmit path (QF17) shows how a completion callback can
outlive hardware completion and why fixing it with software flags requires
careful reasoning about thread interleavings.

\textbf{Original defect.} When an application flushes serial output, the
kernel resets the transmit buffer's byte count to zero under the port
lock~\cite{linux_serial_api}.
Because the Samsung driver has no flush handler, a completion callback from
an earlier DMA transfer that already finished in hardware can still wake up
later and subtract the old transfer's byte count from that freshly zeroed
counter. Our checker flags this lingering callback as a violation while a
hardware-only check misses it (Section~\ref{sec:finality-ablation}), and
under unmodified QEMU timing the resulting counter wrap hung serial output
in 10 of 40 boots.

\textbf{Why fixing this is subtle.} Because the flush handler holds the port
lock, it cannot block waiting for a running callback to finish without
deadlocking if that callback also tries to take the port lock. Instead of
waiting for the callback to retire, a repair has to leave the callback
scheduled and use driver flags so the callback realizes its bytes were
already flushed and skips updating the buffer count. Getting those flags
right across concurrent operations turned out to be tricky, and our own
first two patches both left races open. Our first patch stopped DMA and
cleared the driver's active-transfer flag during a flush, but if a new
transfer started before the old callback ran, the old callback saw the flag
set again and subtracted its stale count from the new transfer's data. Our
second patch (v2) instead set a flush flag to tell the callback to skip its
update, but failed when a flow-control stop (\texttt{stop\_tx}) ran
alongside a flush, as traced in Figure~\ref{fig:samsung-txflush-race}.
After the transfer finishes in hardware (step~0), the callback begins by
reading its byte count $n$ before taking the port lock (step~1). In that
unlocked window, a flush under the port lock empties the transmit buffer
and sets the flush flag to~1 (step~2), and a concurrent flow-control stop
under the lock skips its own update, stops DMA, and resets the flush flag
back to~0 (step~3). When the callback finally acquires the lock, it sees the
flush flag cleared and subtracts its stale count $n$ from the empty buffer, underflowing the
subtraction so the computed FIFO length wraps (step~4) and \texttt{tcdrain()}
hangs (step~5). Our driver-level Lean model separates hardware completion,
callback dispatch, and the callback's locked body, and allows DMA
termination to cancel only callbacks that have not yet started. Using this
model, we proved that v2 never advances the buffer for flushed bytes on any
interleaving without a flow-control stop, and generated the interleaving of
Figure~\ref{fig:samsung-txflush-race} as an executable counterexample whose
hang we then reproduced in QEMU in 3 of 10 natural boots and 10 of 10
delayed boots.

\textbf{Scoped repair and proof.} To close this window, our third patch (v3)
has the callback acquire the port lock before reading any transfer state so
it only subtracts bytes for a completed transfer that is still marked active
and has not been flagged as flushed. Because our general finality checker only checks whether a callback has
retired rather than what its internal flags do, we built a separate
driver-level model in Lean that links each event to its source line and
tracks the buffer count, transfer identity, flags, and port lock. Its
invariant supplies the extra reasoning needed to justify our flag-based
repair beyond the general finality abstraction. To prove that no callback ever subtracts already flushed bytes
($\neg\mathit{stale}(s)$), we show that whenever a transfer is still marked
active ($\mathit{prog}(s)$) after a flush has discarded its bytes
($\mathit{gone}(\mathit{cur}(s))$), the flush flag ($\mathit{mark}(s)$) is
guaranteed to remain set, preserving the state invariant
\[
\begin{aligned}
\mathit{Inv}_3(s) \iff{}& \neg\mathit{stale}(s)\\
&\land \bigl(\mathit{prog}(s) \land \mathit{gone}(\mathit{cur}(s))
\Rightarrow \mathit{mark}(s)\bigr).
\end{aligned}
\]
This invariant holds because a flush sets $\mathit{mark}(s)$ while a
flow-control stop always clears both $\mathit{prog}(s)$ and
$\mathit{mark}(s)$ together under the port lock. When a late callback from
an older transfer finally takes the lock, it either sees $\mathit{prog}(s)$
cleared and exits, sees $\mathit{mark}(s)$ set and skips the flushed bytes,
or accounts a newer completed transfer once and clears $\mathit{prog}(s)$ so
that the newer transfer's own callback simply returns without accounting it
a second time. Across 80 QEMU boots of our stop and flush workloads, v3
completed with zero hangs. While this proof guarantees that v3 never subtracts flushed bytes across any
sequence of modeled operations, including concurrent flow-control stops, it
does not establish full buffer-accounting correctness or deadlock freedom,
as our model also shows a separate recursive-locking window where starting a
new transfer on the PL330 controller under the port lock can synchronously
run a pending completion callback that tries to take the same lock again.

\subsection{MXS I\textsuperscript{2}C}
\label{sec:mxs-case}

The MXS I\textsuperscript{2}C driver runs each transfer by submitting a
linked chain of descriptors to the APBX controller so that later descriptors
wait in the queue while earlier ones run. When a receive transfer times out,
however, the driver frees and unmaps its DMA buffer without stopping the
descriptor chain, leaving the controller able to move on to the next queued
descriptor and write into freed memory. Because our checker tracks every
submitted descriptor even before the hardware starts running it, it flags
this timeout path and shows a queued descriptor writing into the released
buffer. We fix this bug by canceling the entire descriptor chain on timeout
before unmapping and freeing the buffer, which stops both the running
transfer and all queued descriptors behind it.

\subsection{DesignWare MMC}
\label{sec:dw-mmc-case}

In external DMA mode, the DesignWare MMC driver (\texttt{dw\_mmc}) submits
transfers through a function-pointer table and schedules a background
workqueue to clean up after data errors. Because that error workqueue and
the normal DMA completion callback run on separate threads without
synchronizing with each other, they can execute in either order. When the
completion callback happens to finish first, the transfer is already done
before the error workqueue unmaps the buffers. When the error workqueue runs
first, however, it calls an asynchronous DMA stop routine and immediately
unmaps the buffers while the transfer and its callback are still in flight,
which our checker flags as a violation on controllers like PL330 whose stop
routine returns before the hardware halts.

\section{Evaluation}
\label{sec:evaluation}
\label{sec:investigation-methodology}
\label{sec:implementation}

We evaluated QUIETUS across 157 Linux DMAengine client files and supplemented
that scan with targeted audits of other Linux subsystems and Zephyr drivers.
As we developed our model, we uncovered 19 initial bugs through manual code
review and early searches, and we then encoded four recurring bug patterns
as automated search rules (Table~\ref{tab:detection-rules}, where arrows
show event order and boldface marks the premature handoff). Rules A, B, and
C flag paths that unmap a buffer while DMA is still submitted (Rule A),
right after a request-only stop (Rule B), or before calling stop at all
(Rule C), while Rule D flags serial drivers that reset their transmit FIFO
while a DMA completion callback is still pending. Running these completed
rules across the same Linux driver files uncovered 13 additional bugs, which
we track separately from the 19 development bugs after merging duplicate
alerts and keeping only paths reachable through an existing kernel
configuration or device-tree binding.

\begin{table}[t]
\centering
\caption{DMA lifecycle patterns recognized by QUIETUS.}
\label{tab:detection-rules}
\footnotesize
\newcommand{\ev}[1]{\textsf{#1}}
\newcommand{\rel}[1]{\textsf{\textbf{#1}}}
\newcommand{\then}{\,$\rightarrow$\,}
\newcommand{\rdesc}[1]{\newline{\scriptsize\itshape #1}}
\begin{tabularx}{\columnwidth}{@{}c>{\raggedright\arraybackslash}X
    >{\scriptsize}l@{}}
\toprule
\textbf{Rule} & \textbf{Pattern} & \footnotesize\textbf{Event order}\\
\midrule
A & \textbf{Outstanding}\rdesc{Unmap while DMA remains submitted.}
  & \ev{issue}\then\rel{unmap}\\
\addlinespace[2pt]
B & \textbf{Request-only}\rdesc{Unmap after a nonfinal stop request.}
  & \ev{issue}\then\ev{stop$_{\text{req}}$}\then\rel{unmap}\\
\addlinespace[2pt]
C & \textbf{Late stop}\rdesc{Unmap before termination.}
  & \ev{issue}\then\rel{unmap}\then\ev{stop}\\
\addlinespace[2pt]
D & \textbf{FIFO reset}\rdesc{Reset with TX DMA completion pending.}
  & \ev{issue}\then\rel{reset}\then\ev{complete}\\
\bottomrule
\end{tabularx}
\end{table}

\begin{table}[!b]
\centering
\caption{Root causes of the 32 DMA lifecycle findings.}
\label{tab:root-causes}
\footnotesize
\setlength{\tabcolsep}{4pt}
\begin{tabularx}{\columnwidth}{@{}>{\raggedright\arraybackslash}p{0.42\columnwidth}
    >{\raggedright\arraybackslash\scriptsize}X rr@{}}
\toprule
\textbf{Root cause} & \footnotesize\textbf{Failure pattern} & \textbf{Linux}
  & \textbf{Zephyr}\\
\midrule
\textbf{Stop requested, not awaited} & Release follows a stop request, not completion & 8 & 2\\
\addlinespace[2pt]
\textbf{Issued DMA not stopped} & Timeout/error leaves issued DMA outstanding & 7 & 0\\
\addlinespace[2pt]
\textbf{Completion after FIFO reset} & Callback updates a FIFO already reset & 5 & 0\\
\addlinespace[2pt]
\textbf{Unmap precedes DMA stop} & DMA mapping removed before stopping transfer
  & 4 & 0\\
\addlinespace[2pt]
\textbf{Release callback runs too early} & RX buffer released while DMA still enabled & 0 & 2\\
\addlinespace[2pt]
\textbf{Copyback after buffer free} & CPU copyback writes into freed buffer & 1 & 0\\
\addlinespace[2pt]
\textbf{Buffer returned during DMA} & Buffer returned while DMA may write & 1 & 0\\
\addlinespace[2pt]
\textbf{Error cleanup races with DMA} & Error cleanup unmaps before completion
  & 1 & 0\\
\addlinespace[2pt]
\textbf{DMA restarted after stop} & Callback submits another DMA transfer & 1 & 0\\
\midrule
\textbf{Total} & & \textbf{28} & \textbf{4}\\
\bottomrule
\end{tabularx}
\end{table}

\subsection{Findings and Distribution}
\label{sec:evaluation-findings}

We uncovered 32 findings across 29 drivers, comprising 28 findings in 25
Linux drivers and four findings in four Zephyr drivers, which
Table~\ref{tab:root-causes} groups by primary cause. Every finding is backed
by a machine-checked violation in its lifecycle model and validated against
the driver source and controller guarantee. We have filed disclosures for 22
of these findings with upstream maintainers and are preparing reports for
the remaining ten.

As shown in Table~\ref{tab:root-causes}, over half of our findings occur
when a driver releases a buffer right after issuing a stop request that does
not wait for completion or abandons submitted DMA work along a timeout or
error path. In the remaining findings, the driver either unmaps or returns a
buffer before stopping DMA, or leaves a completion callback or bounce-buffer
copyback pending after the buffer is reset or freed.

\subsection{Deferred Software Copyback Census}
\label{sec:copyback-census}

Because the SH~Mobile bug (Section~\ref{sec:shmobile-case}) showed that
freeing a buffer before unmapping it can corrupt memory through a SWIOTLB
bounce-buffer copyback even after the hardware stops, we wanted to know how
often this reversed cleanup order appears across the wider Linux kernel. We
therefore scanned 835 Linux driver files for paths that free a buffer before
unmapping or syncing its DMA address, and we manually audited every match
involving the I\textsuperscript{2}C bounce-buffer helpers along with a
random sample of general unmap sites. This census uncovered five drivers
with a reversed free-before-unmap order in source code, though whether that
order can actually trigger a use-after-free write at runtime depends on
whether the target platform uses bounce buffers.

Two of those five drivers, SH~Mobile I\textsuperscript{2}C and the SMSC9420
Ethernet driver, can use bounce buffers in realistic configurations and we
reproduced both bugs under SWIOTLB bouncing (Table~\ref{tab:threat-cases}).
In SMSC9420, for example, the hardware only supports 32-bit DMA addresses,
so whenever the kernel allocates a receive buffer above 4\,GiB without an
IOMMU, SWIOTLB automatically steps in and bounces the
transfer~\cite{linux_dma_howto,linux_swiotlb}. We reproduced this bug in an emulated ARM64 kernel using KUnit tests that
invoke the driver's real receive-ring teardown under KASAN, with SWIOTLB
bouncing either forced directly or triggered by allocating buffers above
4\,GiB. By contrast,
MXS I\textsuperscript{2}C runs on i.MX23 and i.MX28 boards that do not
normally enable SWIOTLB (its counted finding in our corpus instead concerns
queued descriptors), and we have not established whether bouncing is
reachable in normal deployments for the remaining two candidates in the
GRETH Ethernet driver on SPARC LEON or the mlx5 page allocator error path.
We keep this follow-up census separate from our 32 main findings.

\subsection{Detection Effectiveness}
\label{sec:detection-effectiveness}

To see what our lifecycle reconstruction adds beyond a purely syntactic
pattern search, we compared QUIETUS against four Coccinelle~\cite{lawall2018coccinelle} semantic patches
on ten historical kernel fixes and across our 157 Linux DMAengine client
files. While both tools recovered seven of the ten historical fixes, on the
157 driver files Coccinelle flagged 50 sites (29 overlapping our candidates)
but missed bugs where DMA submission, termination, and buffer release are
split across multiple helper functions, such as in the StarFive crypto
drivers and Qualcomm's QUP I\textsuperscript{2}C error path.

\textbf{Candidate funnel.} Beyond catching cross-function bugs that local
patterns miss, our lifecycle reconstruction also filters out noisy pattern
matches where a stop call and a buffer release appear in the same driver
without actually acting on the same transfer (Table~\ref{tab:funnel}).
Across the 157 DMAengine client files, our three unmap-ordering rules (Rules
A through C in Table~\ref{tab:detection-rules}) flagged 52 candidate sites,
and our automatic check cut that list in half by certifying the 26 sites
where submission, stop, and release share a transfer and violate finality,
giving maintainers a concrete trace of the lingering operation. We then
manually reviewed those 26 certified sites against the driver source and
confirmed 19 real bug sites across 14 findings (eight new findings and six
development findings), while excluding the other seven sites, which consisted of six false
positives (where the driver waited for the transfer through a completion our
analysis missed, or stopped a different transfer) and one site whose DMA
code is unreachable in any in-tree kernel build. Likewise, across 105 serial driver
files, our FIFO-reset rule (Rule D in Table~\ref{tab:detection-rules}) found
14 transmit-DMA tables, automatically cleared eight that properly guard
their flushes, and certified six violations across five new findings. In
total, this automated pipeline uncovered 13 new findings and also
rediscovered nine of our 15 Linux development findings, certifying six of
them automatically, while we wrote manual models for the other three, just
as we did for the remaining six Linux development findings and the four
Zephyr findings whose cleanup logic falls outside our four search rules.

\begin{table}[t]
\centering
\caption{Automated search funnel across Linux drivers.}
\label{tab:funnel}
\footnotesize
\setlength{\tabcolsep}{3pt}
\begin{tabular}{@{}lrr@{}}
\toprule
\textbf{Stage} & \textbf{Rules A--C} & \textbf{Rule D}\\
\midrule
Raw matches / transmit-DMA tables & 54 & 14\\
Distinct sites or tables & 52 & 14\\
Certified (validator and Lean) & 26 & 6\\
Kept after manual review & 19 & 6\\
\quad in development findings & 7 sites & 0\\
\quad in new tool findings & 12 sites & 6 tables\\
Counted findings & 8 new & 5 new\\
\bottomrule
\end{tabular}
\end{table}

\subsection{Comparison with Existing Analyses}
\label{sec:tool-comparison}

To see whether existing runtime DMA and memory-safety tools already catch
false finality bugs, we ran Linux's built-in DMA-API debugger~\cite{linuxDmaApi},
DMARacer~\cite{dmaracer}, and KASAN~\cite{linuxKasan} on the SH~Mobile timeout copyback bug
(Table~\ref{tab:tool-comparison}). Before testing our finding, we ran each
tool on known bugs as a smoke test to ensure the setup was working properly.

\begin{table}[!b]
\centering
\caption{Runtime tool comparison on the SH~Mobile copyback bug.}
\label{tab:tool-comparison}
\footnotesize
\setlength{\tabcolsep}{3pt}
\begin{tabularx}{\columnwidth}{@{}>{\raggedright\arraybackslash}p{0.28\columnwidth}
    >{\raggedright\arraybackslash}p{0.34\columnwidth}
    >{\raggedright\arraybackslash}X@{}}
\toprule
\textbf{Tool} & \textbf{Baseline check} & \textbf{SH Mobile result}\\
\midrule
DMA-API debug & Catches 4 seeded misuses &
  No warning (0/10)\\
DMARacer (\texttt{memset}) & Reproduces ATA benchmark &
  No alarm on copyback\\
DMARacer (byte store) & Reproduces ATA benchmark &
  Flags new owner's store\\
KASAN & Catches invalid CPU writes &
  Catches copyback UAF (50/50)\\
\bottomrule
\end{tabularx}
\end{table}

\textbf{DMA-API debugging.} Linux's DMA-API debugger stayed silent both on
the SH~Mobile bug and on a minimal streaming-mapping test that frees a
mapped buffer before unmapping it. Because the debugger checks DMA API usage
and mapping consistency rather than whether accesses from a buffer's
previous use have retired, the intervening \texttt{kfree} triggers no check
and the later matching unmap stays silent even though the buffer was already
freed.

\textbf{DMARacer and KASAN.} We ran our SH~Mobile test once for each
buffer-reuse mode inside DMARacer's emulated kernel with bounce buffering
forced on, showing what DMARacer observes during the late copyback rather
than measuring a detection rate. When the driver calls unmap, DMARacer stops
monitoring the DMA buffer right before SWIOTLB copies the received bytes
into the freed memory, so the copyback write itself goes unnoticed. When the
new owner initialized the reallocated object with \texttt{memset}, that
untracked copyback corrupted the object without raising any alarm, whereas
when the new owner wrote to the object byte by byte before unmap, DMARacer
flagged the new owner's write rather than the driver's late unmap. KASAN did catch the SWIOTLB copyback because that
copyback is a CPU \texttt{memcpy} into freed slab memory, but only after we
manually built a test harness that forced both the I\textsuperscript{2}C
transfer timeout and SWIOTLB bouncing, whereas KASAN cannot observe direct
hardware DMA writes (such as our STM32 bug) or driver-state corruption (such
as our Samsung UART bug) and never flags error paths that are not triggered
at runtime.

\subsection{Contribution of Finality Semantics}
\label{sec:finality-ablation}

Our finality check tracks three things that a simpler analysis might ignore,
namely whether a stop call actually waits for hardware to halt, whether
queued descriptors are waiting behind the active transfer, and whether
software callbacks or bounce-buffer copybacks can still run after the
hardware finishes. To see how much each of these rules matters, we re-ran
our checker with each rule turned off one at a time
(Table~\ref{tab:ablation-corpus}).

Table~\ref{tab:ablation-corpus} covers all 60 violating sites across the 51
models of our manifest, comprising 54 sites from 31 findings and six from
candidates excluded on source review or found unreachable. When we assume that
every stop call halts DMA immediately (\emph{every stop final}), the checker
changes 26 of those 60 model-violation verdicts, falsely marking two buggy
\texttt{stm32f7-i2c} receive paths as safe and leaving 24 other sites
unresolved. When we ignore queued descriptors until they start running on
the channel (\emph{active only}), the checker misses the MXS timeout bug
where a queued descriptor writes into freed memory. Turning off tracking for
callbacks and bounce-buffer copybacks (\emph{device only}) does not change
those 60 verdicts because those models represent only hardware transfers.
When we test callbacks and copybacks on a separate suite of 15 buggy models,
covering SH~Mobile and Samsung UART alongside 11 controlled test models that
isolate each bug pattern, a device-only check falsely declares both drivers
safe and misses six of the 15 models overall, because the hardware transfer
has already stopped while the bounce-buffer copyback or completion callback
is still pending.

\begin{table}[t]
\centering
\caption{Verdicts of weakened rules on the 60 model-violating sites.}
\label{tab:ablation-corpus}
\footnotesize
\begin{tabular}{@{}lrrr@{}}
\toprule
\textbf{Rule} & \textbf{Violation} & \textbf{Unresolved} & \textbf{Established}\\
\midrule
Full semantics & 60 & 0 & 0\\
Device only & 60 & 0 & 0\\
Every stop final & 34 & 24 & 2\\
Active only & 59 & 1 & 0\\
\bottomrule
\end{tabular}
\end{table}

\subsection{Checking Cost and Modeling Effort}
\label{sec:replay}

Across the 157 Linux DMAengine client files on eight threads, our pattern
search finishes in 7\,s, lifecycle reconstruction takes about 70\,s, and
certificate generation takes 7\,s. Building the Lean development from
scratch takes about 100\,s, and checking all 66 driver models (108 handoff
sites across original and repaired drivers) in the Lean kernel takes about
10\,s, yielding 60 violations, 41 established handoffs, six unresolved
sites, and one unreachable site. Nearly half of those models (31 of 66) were generated automatically by Rules
A through D, corresponding to the 32 certified sites in
Table~\ref{tab:funnel} minus one rejected false positive. Those 31 models
needed human effort only to review the resulting findings against the driver
source, while for more complex drivers we wrote compact models (spanning 12
to 60 lines or 8 to 14 events) alongside structured path certificates linked
to pinned source lines.

\begin{table*}[!t]
\centering
\caption{QUIETUS compared with the closest formal models.}
\label{tab:formal-comparison}
\scriptsize
\setlength{\tabcolsep}{3pt}
\begin{tabularx}{\textwidth}{@{}>{\raggedright\arraybackslash}p{0.15\textwidth}
    >{\raggedright\arraybackslash}X
    >{\raggedright\arraybackslash}X
    >{\raggedright\arraybackslash}X@{}}
\toprule
& \textbf{I/O separation (Yu et al.~\cite{yu2021ioseparation})} & \textbf{RVM (Williams et al.~\cite{williams2008rvm})} & \textbf{QUIETUS}\\
\midrule
\textbf{Tracked state} &
  Drivers, devices, partitions, and I/O objects (including transfer
  descriptors and device active status) &
  Per-device safety state along with monitored and unmonitored DMA memory
  regions &
  Memory regions with ownership epochs and handoff modes alongside device,
  software, and finalizer authorities\\
\addlinespace[2pt]
\textbf{Safety property} &
  No transfer crosses a partition boundary and only hardcoded descriptors
  are reused across partitions &
  A driver accesses only memory it owns and programs DMA addresses only
  within its allocations &
  No operation from an earlier epoch performs a conflicting access after a
  buffer handoff\\
\addlinespace[2pt]
\textbf{Queued and future work} &
  Checks transitive descriptor reachability so no active device can reach
  an object being deactivated &
  Avoids mid-execution reclamation by freeing DMA memory only after device
  reset at driver exit &
  Tracks configured and pending descriptors as outstanding authorities and
  keeps running transfers unretired across request-only stops\\
\addlinespace[2pt]
\textbf{Callbacks and copybacks} &
  Does not separately model callback or copyback retirement &
  Does not separately model callback or copyback retirement &
  Tracks completion callbacks as software authorities and bounce-buffer
  copybacks as unmap finalizers\\
\addlinespace[2pt]
\textbf{Hardware assumptions} &
  Assumes inactive devices issue no transfers under global device and
  driver axioms &
  Relies on a manually written safety specification for each device &
  Uses per-operation controller contracts and tests all outcomes when a
  contract is unknown\\
\addlinespace[2pt]
\textbf{System changes} &
  Requires a verified separation kernel to mediate every I/O transfer &
  Runs drivers in user space beneath a runtime reference monitor &
  Checks reconstructed lifecycles of existing C drivers without modifying
  them\\
\bottomrule
\end{tabularx}
\end{table*}

\section{Discussion and Limitations}
\label{sec:discussion}
\label{sec:formal-guarantees-fidelity}
\label{sec:hardware-validation}
\label{sec:responsible-disclosure}

\noindent\textbf{Formal guarantees and source fidelity.}
Our proofs apply to the lifecycle models supplied to our checker. Every
reported violation comes with an executable witness in the model, whereas
establishing safe retirement requires declared completeness for the modeled
operations and paths along with finality across every outcome of unknown
controller contracts (Section~\ref{sec:lean-implementation}). Because
exhaustively checking a supplied model does not by itself guarantee that the
model captures every behavior of the C implementation, carrying a verdict
back to a real driver depends on accurate buffer aliases, reachable path
orderings, and justified controller contracts, which we verify through
automated source-line checks and manual code review. While our automated
frontend extracts common DMA API patterns directly from source code,
lifecycles involving linked descriptor chains, callback rearming, or
cross-context synchronization require explicit models and manual reasoning.
Because we exclude uncertified candidates from our finding count, our 32
findings do not measure the total prevalence of DMA lifecycle bugs across
the kernel, and the 13 additional bugs found by our automated rules come
from the same driver population used during development rather than unseen
drivers.

\noindent\textbf{Authority abstraction and repair scope.}
Because our general semantics conservatively allows any unretired operation
to perform its recorded access, a callback whose internal state flag always
skips that access still fails finality even when the driver avoids the stale
update at runtime. Proving that such a flag-based repair is safe requires an
additional driver invariant, as our Samsung UART analysis demonstrates
(Section~\ref{sec:samsung-case}). Even there, our v3 proof specifically
establishes that no callback advances the transmit buffer for flushed bytes
within the driver-level model rather than proving full driver correctness,
as the model still exposes a recursive-locking window on the PL330
controller that our 80 completed QEMU boots do not rule out.

\noindent\textbf{Hardware dependence and disclosure.}
A violation in our model shows that a cleanup path leaves an unsafe race
window open, whereas whether a late access actually corrupts memory at
runtime depends on thread scheduling, DMA mapping mode, and how quickly the
hardware controller drains in-flight transfers. We have filed disclosures
for 22 of our 32 findings with proposed patches and supporting evidence and
are preparing reports for the remaining ten ahead of the conference
deadline, conducting all runtime experiments on our own development boards
and local emulated setups.

\section{Related Work}
\label{sec:related-work}

\noindent\textbf{Closest formal models.}
While kernel DMAengine documentation states that drivers must retire
outstanding accesses before reusing memory~\cite{linuxDmaEngine}, existing
formal approaches enforce related rules at different abstractions and
ownership boundaries (Table~\ref{tab:formal-comparison}).

Yu et al.~\cite{yu2021ioseparation} formalize I/O separation in Dafny and
link their model to verified I/O kernel code. Before deactivating and
reassigning an object, the kernel checks the transitive closure of the
descriptor graph so no active device can reach it, accounting for future
transfers reachable through descriptors. Their model assumes, however, that
an inactive device performs no I/O and omits completion callbacks and
bounce-buffer copybacks that run after device deactivation. Williams et
al.~\cite{williams2008rvm} instead build a runtime reference validation
mechanism (RVM) that checks device interactions and programmed DMA addresses
against device-specific safety specifications, avoiding the need to prove
future device silence during execution by holding DMA allocations until the
driver exits after a device reset.

Haglund and Guanciale~\cite{haglund2022dmaisolation,haglund2020trustworthy}
develop HOL4 models and proofs for DMA isolation, providing a reusable
controller framework for descriptor queues and in-flight requests and
modeling teardown completion in a NIC study to keep device accesses within
permitted memory regions. Rather than proving spatial isolation, we focus on
ownership transitions inside a running driver and check a joint retirement
obligation across hardware transfers, completion callbacks, and deferred
copybacks, using explicit provider contracts to distinguish cleanup calls
that guarantee retirement from those that leave it unresolved.

\noindent\textbf{Driver verification and ownership-based prevention.}
Compositional kernel verification~\cite{chen2016compositional} provides
reasoning principles for interrupts, hardware, and drivers inside a verified
operating system, while Termite-2~\cite{ryzhyk2014termite} synthesizes
drivers directly from device and OS specifications.

Pancake~\cite{zhao2025pancake,tyler2026pancakeviper} verifies an Ethernet
driver against models of its device and OS interfaces, tracking how buffers
move among the OS, driver, and device to expose protocol violations. While
Pancake's ownership discipline is closely related to ours, Pancake verifies
an annotated driver implementation, whereas we apply a common retirement
checker to lifecycle models reconstructed from existing Linux and Zephyr C
drivers and rely on source validation to connect each model to the driver
code.

Tock~\cite{levy2017tock} uses Rust's type system and typed hardware
abstractions to restrict memory and DMA buffer access, and
Abacus~\cite{potyondy2026abacus} extends typestate reasoning to device
protocols whose state changes asynchronously through hardware activity.
Whereas these systems prevent bugs by constraining the interfaces used to
write new drivers, we check whether cleanup paths across callbacks, timeout
handlers, and unmap routines in existing C drivers actually retire their
outstanding operations.

\noindent\textbf{DMA races and static driver analysis.}
SADA~\cite{bai2021sada} combines alias analysis, flow-sensitive checking,
and constraint solving to find unsynchronized DMA accesses and unsafe uses
of device-controlled data, while DMARacer~\cite{dmaracer} dynamically tracks
DMA memory accesses and uses taint analysis to assess their security impact.
Whereas both tools analyze shared memory between drivers and devices, we
check the specific handoff boundary where a driver releases or reuses a
resource while an operation from its previous use can still touch it.

Our SH~Mobile experiments show how this handoff obligation extends beyond
the hardware transfer itself. In our tested DMARacer setup, its unmap monitor
stopped tracking the buffer before SWIOTLB ran its CPU copyback, leaving the
copyback write unreported even though byte-by-byte reuse triggered an alarm
on the new owner's store (Section~\ref{sec:tool-comparison}). We instead
model the pending copyback explicitly as a finalizer authority and check its
lifetime at the buffer handoff, including error paths that a runtime trace
may never exercise.

Broader static driver analyses target complementary bugs. Static Driver
Verifier~\cite{ball2006thorough} checks API protocols against OS models,
DR.~CHECKER~\cite{machiry2017drchecker} applies pointer and taint analysis
to find Linux driver vulnerabilities, DCUAF~\cite{bai2019dcuaf} checks
concurrent driver functions for use-after-free bugs, and
Hector~\cite{saha2013hector} flags missing resource cleanup on error paths.
We share their focus on error and teardown paths while formalizing the
exact retirement rules for queued descriptors, request-only stops,
callbacks, and bounce-buffer copybacks.

\noindent\textbf{DMA isolation and temporal protection.}
Markuze et al.~\cite{markuze2016true} show how delayed IOTLB invalidations
leave memory exposed to devices after unmap,
Thunderclap~\cite{markettos2019thunderclap} exposes weaknesses in OS IOMMU
protections against untrusted peripherals, later work characterizes
sub-page exposure within mapped pages~\cite{markuze2021compound}, and
DMAAUTH~\cite{wang2024dmaauth} enforces spatial and temporal protection
using authenticated DMA pointers that revoke access at unmap. Together,
these works show why DMA protection must bound both where and how long a
device can access memory.

On embedded systems where an MPU restricts CPU accesses without mediating
DMA, D-Box~\cite{mera2022dbox} uses capability policies and a trusted DMA
service to authorize transfers, while Xu et al.~\cite{xu2026mpudma} model
CPU execution, MPU rules, and multichannel DMA to verify memory isolation.
We address the complementary lifetime of operations that the driver itself
authorized under its controller's contract, since revoking device access
does not retire a scheduled CPU callback or finish a pending SWIOTLB
copyback, and our lifecycle checks do not replace hardware isolation against
rogue peripherals.

\noindent\textbf{Testing, debugging, and synchronization.}
PeriScope~\cite{song2019periscope} and DICE~\cite{mera2021dice} fuzz
peripheral and DMA input channels to trigger bugs at runtime, and
KASAN~\cite{linuxKasan} catches invalid CPU memory accesses such as the
SWIOTLB copyback write in our SH~Mobile harness. While these dynamic tools
catch bugs on paths that a test actually executes, we check retirement
obligations across all modeled cleanup paths and require declared
completeness before calling a handoff safe.

Linux's DMA-API debugger~\cite{linuxDmaApi} checks that map and unmap calls
use matching parameters, catching all four of our seeded misuses while
staying silent on the SH~Mobile copyback bug
(Section~\ref{sec:tool-comparison}). Coccinelle~\cite{lawall2018coccinelle}
matches syntactic teardown patterns in source code, which we extend by
linking those calls to buffer identity, lingering operations, and controller
stop guarantees before verifying their behavior in Lean. Similarly, while
DMA fences~\cite{linuxDmaFence} synchronize asynchronous work in supported
subsystems once a driver wires up the right dependencies, we check whether
every modeled operation that could conflict with the next owner has actually
retired at the handoff.

\noindent\textbf{How QUIETUS distinguishes itself.}
We bring these threads together at the buffer ownership boundary. Our
operational semantics tracks hardware transfers, queued descriptors,
completion callbacks, and bounce-buffer copybacks across ownership epochs
while separating request-only stops from final retirement, and our verified
checker evaluates reconstructed driver lifecycles under explicit controller
contracts. Every reported violation comes with an executable witness trace
in the model, while establishing safe retirement requires declared
completeness across every unknown contract outcome. Our production findings
show why each distinction is needed, as catching the SH~Mobile bug requires
tracking bounce-buffer copybacks after hardware stop and fixing the Samsung
UART bug requires tracking callback identity and proving a state-guard
invariant across concurrent flow-control stops.

\section{Conclusion}
\label{sec:conclusion}

We presented QUIETUS, a verification framework that catches false finality
at DMA buffer ownership handoffs. We formalized a unified operational
semantics in Lean covering hardware transfers, queued descriptors,
completion callbacks, and bounce-buffer copybacks, and we built a verified
checker that evaluates reconstructed driver lifecycles under explicit
controller stop contracts. Across Linux and Zephyr, we uncovered 32
lifecycle violations in 29 drivers and reproduced representative memory
corruption and availability bugs on physical hardware and in kernel
emulation.

Our runtime experiments and semantic ablations show that queued work,
controller-specific stop guarantees, and lingering callbacks and copybacks
all determine whether reclaiming a buffer is actually safe. By checking
these obligations right at the ownership handoff, we expose modeled traces
where incomplete cleanup fails and check whether a proposed fix satisfies
every retirement obligation under explicit source and controller
assumptions.


\clearpage
\bibliographystyle{IEEEtran}
\bibliography{references}

\end{document}